\documentclass{article}

\usepackage{authblk}
\usepackage[utf8]{inputenc} % allow utf-8 input
\usepackage[T1]{fontenc}    % use 8-bit T1 fonts
\usepackage{hyperref}       % hyperlinks
\usepackage{url}            % simple URL typesetting
\usepackage{booktabs}       % professional-quality tables
\usepackage{amsfonts}       % blackboard math symbols
\usepackage{nicefrac}       % compact symbols for 1/2, etc.
\usepackage{microtype}      % microtypography
\usepackage{graphicx}       % figures
\usepackage{natbib}
\usepackage{doi}
\usepackage{amsmath, amsthm, amssymb, mathtools, bm}
\usepackage{tabularx, array, enumitem, xcolor}

\usepackage[verbose=true,letterpaper]{geometry}
\AtBeginDocument{
  \newgeometry{
    textheight=9in,
    textwidth=6.5in,
    top=1in,
    headheight=14pt,
    headsep=25pt,
    footskip=30pt
  }
}

\usepackage{setspace}
\newtheorem*{theorem*}{Theorem}
\newtheorem{theorem}{Theorem}

\newtheorem{proposition}{Proposition}
\newtheorem{lemma}{Lemma}
\newtheorem{corollary}{Corollary}
\theoremstyle{definition}
\newtheorem{assumption}{Assumption}

\theoremstyle{remark}

\title{Randomization Tests That Condition on High-Dimensional Covariate Balance}

\author[1]{Zixian Zhao}
\author[*]{Per Johansson}
\affil[1]{Qiuzhen College, Tsinghua University}
\affil[*]{Yau Mathematical Sciences Center, Tsinghua University}

\begin{document}
\maketitle

\begin{abstract}
Randomized experiments are frequently conducted with modest
sample sizes, yet statistical inference typically relies
on Neyman-based methods and their large-sample approximations.
Fisher randomization tests (FRTs) provide an alternative
framework for exact finite-population inference under the
sharp null hypothesis. However, if the realized treatment assignment exhibits substantial covariate imbalance, unconditional FRTs
can suffer from severe conditional size distortions
and reduced power. When baseline covariates are available,
a natural question is whether the evidence against the
null hypothesis remains compelling given the observed
covariate imbalance. Conditioning on exact covariate balance
addresses this question for a few discrete covariates, but
becomes infeasible when covariates are continuous or numerous.

This paper develops an approximate conditional Fisher
randomization test (CFRT) based on an observed-centered
Mahalanobis discrepancy, implemented via rejection sampling.
Within a finite-population framework that evaluates calibration
across prespecified covariate-imbalance strata, we characterize
the asymptotic conditional and overall rejection probabilities,
derive explicit non-asymptotic bounds on neighborhood
approximation distortion, and establish local-alternative
power gains over unconditional tests. To accommodate
high-dimensional candidate covariates, we precede conditioning
with arm-specific Lasso selection. Monte Carlo simulations
in low- and high-dimensional designs, together with an
application to a randomized clinical resuscitation training
trial, demonstrate more uniform conditional calibration and
efficiency gains over existing randomization tests. The
empirical application further illustrates how conventional
regression adjustment can alter both treatment-effect
estimates and statistical conclusions.
\end{abstract}

\section{Introduction}
\label{sec:intro}

Randomized experiments are now a central tool across scientific disciplines. Data from the World Health Organization's International Clinical Trials Registry Platform (ICTRP) indicate that tens of thousands of new trials are initiated each year.\footnote{For example, in 2024 the WHO Western Pacific region registered 27,172 new trials, while the African region registered 1,049 \citep{ICTRP_2025}. Publication‑based evidence is consistent: a large machine‑learning audit of PubMed identified approximately 463,000 randomized controlled trial (RCT) articles published between 1990 and 2020, corresponding to 17,000–20,000 new RCT publications per year in the most recent decade \citep{BMJ_global_2021}.} Their appeal stems from the fact that randomization creates treatment groups that are comparable in expectation, allowing credible causal inference under relatively weak assumptions. However, most experiments are not conducted at large scale. Across medicine, public health, psychology, and development economics, sample sizes are often modest due to ethical, logistical, or financial constraints. For example, the global median sample size of medical RCTs is only 72 participants (IQR $32-–195$) \citep{BMJ_global_2021}. A recent review of 266 musculoskeletal RCTs found that only 25\% reported a sample-size calculation, and trials lacking such calculations tended to be smaller \citep{Bleakly_etal_2025}. Taken together, these findings suggest that a substantial share of empirical evidence is derived from small experiments. Because randomization balances covariates only in expectation, such studies may exhibit substantial chance imbalances in baseline characteristics, while inferential procedures that rely on large-sample approximations may perform poorly in finite samples.

Small experiments call for inferential procedures that remain reliable in finite samples. Randomization-based inference provides a natural solution. The Fisher randomization test (FRT) exploits the known randomization mechanism to provide exact Type I error control under the sharp null hypothesis without requiring distributional assumptions \citep{Rubin1980b}. The FRT controls Type I error exactly when averaged over repeated randomizations. Researchers, however, observe only a single realized assignment. If that assignment happens to be unusually imbalanced, inference based on the unconditional randomization distribution may exhibit substantial conditional size distortions. If the assignment is unusually well balanced, the unconditional analysis fails to exploit this information and consequently sacrifices power \citep{Hennessy2015ACR, Johansson_Nordin_2022}.

The concern is particularly relevant when baseline covariates are observed, as they can be used to improve the finite-sample performance of randomization-based inference. Such information may be incorporated either at the design stage, through procedures that promote covariate balance ex ante, or at the analysis stage, through methods that adjust inference ex post.

At the analysis stage, two approaches are commonly used. The first modifies the test statistic, for example through ordinary least squares (OLS) regression adjustment \citep{lin_agnostic_2013, ZHAO2021278} or penalized regression. Although asymptotically valid, regression-adjusted procedures can exhibit conditional size distortions in small samples and may lose power when many weakly prognostic covariates are included relative to sample size \citep{freedman_regression_2008}. The second approach, which is the focus of this paper, modifies the reference distribution by restricting attention to treatment assignments whose covariate balance resembles that of the realized experiment, yielding a conditional Fisher randomization test based on rejection sampling (CFRT-RS). The CFRT may be viewed as the analysis-stage analogue of the design-based strategy of rerandomization \citep{morgan_rerandomization_2012, li_asymptotic_2018}. By conditioning on the realized level of covariate balance, it recalibrates inference following an imbalanced assignment while improving power when the conditioning covariates are prognostic.

\citet{Hennessy2015ACR} introduce this method for experiments with categorical covariates. They show that the CFRT improves power relative to the FRT based on the difference-in-means statistic and performs comparably to the FRT based on a regression-adjusted statistic. \citet{Branson_Miratrix_2019} extend this idea to continuous covariates by proposing an approximate conditioning scheme based on the Mahalanobis re‑randomization design of \citet{morgan_rerandomization_2012}.

%Despite these advances, the approach of \citet{Branson_Miratrix_2019} faces two important limitations. First, its theoretical properties are not fully characterized under finite population asymptotics, making it difficult to assess size distortions induced by approximation. Second, it does not scale well to settings with many covariates, where conditioning becomes computationally challenging and potentially unstable.

%Our approach introduces a new conditioning criterion and an efficient algorithm that offers two key advantages compared to the approximate test in \citet{Branson_Miratrix_2019}:

Despite these advances, the approximate procedure of \citet{Branson_Miratrix_2019} faces two important limitations. First, finite-population asymptotic theory provides limited guidance on the size distortions induced by the approximation. Second, the method becomes increasingly challenging to implement and potentially unstable as the number of conditioning covariates grows.

We address these limitations through a new conditioning criterion and an efficient sampling algorithm. 

More specifically, the proposed CFRT-RS has three key properties:

\begin{enumerate}
    \item \textbf{Theoretical guarantees:}
   By basing the conditioning criterion on the adjusted Mahalanobis distance, a scalar measure with well-understood asymptotic properties, the proposed procedure admits rigorous analysis under the finite-population framework. We derive explicit non-asymptotic bounds that quantify the error induced by replacing exact conditioning on the observed covariate imbalance with conditioning on a neighborhood around that imbalance. The bounds are governed by the conditioning radius and characterize the associated power gains from tighter conditioning.
   
    \item \textbf{Computational feasibility:}
   Because the conditioning event is defined through a one-dimensional summary statistic, the conditional reference distribution can be sampled efficiently using rejection sampling. The conditioning neighborhood is calibrated through a target acceptance probability, making the procedure computationally feasible even when the number of covariates is large.

\item \textbf{High-dimensional conditioning:} The approximation error and power gains of the CFRT are governed by the conditioning radius. When the number of candidate covariates grows while only a fixed subset is prognostic, maintaining a fixed acceptance probability requires a larger radius. Consequently, the procedure conditions less tightly on the realized covariate imbalance, increasing approximation error and reducing the power gains from conditioning. We therefore incorporate a Lasso-based variable-selection step prior to conditioning. Using a coupling argument, we show that both conditional size and local power asymptotically coincide with those of an oracle CFRT that conditions on the true prognostic covariates.
\end{enumerate}

The remainder of the paper is organized as follows. Section~\ref{sec:framework} introduces the finite-population framework, contrasts exact, partition, and neighborhood reference rules, and illustrates finite-sample conditional distortions. Section~\ref{sec:approx_cfrt} develops the adjusted Mahalanobis neighborhood CFRT and establishes its asymptotic size, distortion bounds, and local power properties. Section~\ref{sec:highdim} presents the high-dimensional cross-validation-Lasso CFRT algorithm and proves uniform support recovery and oracle transfer. Section~\ref{sec:simulations} reports Monte Carlo simulation results. Section~\ref{sec:application} applies our methodology to a randomized medical simulation-training trial in Singapore \citep{Low_etal_2024}. Section~\ref{sec:conclusion} concludes. Mathematical proofs and numerical size-distortion diagnostics are presented in Appendices~\ref{app:core_proofs}--\ref{app:numerical_size}.

\section{Framework and Finite-Sample Conditional Validity}
\label{sec:framework}

\subsection{Setup and Notation}
Consider a completely randomized experiment on a fixed finite population of $n$ units indexed by $i = 1, \dots, n$, where $n_1$ units are assigned to treatment and $n_0 = n - n_1$ units to control, with treatment proportion $e_n = n_1/n \in (0,1)$. Let $W = (W_1, \dots, W_n)^\top$ denote the treatment assignment vector taking values uniformly in
\[
\mathcal{W}_n = \left\{ w \in \{0,1\}^n : \sum_{i=1}^n w_i = n_1 \right\}, \qquad |\mathcal{W}_n| = \binom{n}{n_1}.
\]
Throughout, potential outcomes and baseline covariates are treated as fixed finite-population arrays, and $\mathbb{P}_n$ (with expectation $\mathbb{E}_n$) denotes probability induced solely by $W \sim \mathrm{Unif}(\mathcal{W}_n)$.

Under the Stable Unit Treatment Value Assumption \citep[SUTVA;][]{Rubin1980b}, each unit possesses fixed potential outcomes $Y_i(0)$ and $Y_i(1)$, and the observed outcome under assignment $W$ is $y_i^{\mathrm{obs}} = W_i Y_i(1) + (1 - W_i) Y_i(0)$. We test Fisher's sharp null hypothesis
\[
H_0 : Y_i(1) = Y_i(0) \quad \text{for all } i = 1, \dots, n,
\]
against the alternative $H_1 : Y_i(1) \neq Y_i(0)$ for at least one unit $i$. Testing a nonzero constant sharp null $Y_i(1) - Y_i(0) = \tau_0$ is accommodated immediately by replacing $y_i^{\mathrm{obs}}$ with the null-adjusted outcome $y_i^{\mathrm{obs}} - \tau_0 W_i$, which also enables confidence interval construction via test inversion.

For any fixed scalar or vector array $a = (a_1, \dots, a_n)^\top$, define the difference-in-means operator
\begin{equation}\label{eq:dm_def}
\mathrm{DM}_n(w, a) = \frac{1}{n_1}\sum_{i=1}^n w_i a_i - \frac{1}{n_0}\sum_{i=1}^n (1 - w_i) a_i.
\end{equation}
In Sections~\ref{sec:framework} and~\ref{sec:approx_cfrt}, each unit carries a fixed $d$-dimensional baseline covariate vector $Z_i \in \mathbb{R}^d$ with positive-definite finite-population covariance matrix $S_{Z,n}^2 = (n-1)^{-1}\sum_{i=1}^n (Z_i - \bar{Z}_n)(Z_i - \bar{Z}_n)^\top$. (Section~\ref{sec:highdim} extends this setup to $K_n$ candidate covariates where $K_n$ may grow with $n$.) Define the covariate imbalance vector, standardized imbalance vector, and unadjusted Mahalanobis distance by
\begin{equation}\label{eq:imbalance_defs}
\Delta_n(w) = \mathrm{DM}_n(w, Z), \qquad
B_n(w) = \sqrt{n e_n (1 - e_n)}\,(S_{Z,n}^2)^{-1/2} \Delta_n(w), \qquad
M_n(w) = \|B_n(w)\|^2,
\end{equation}
where $\|\cdot\|$ denotes the Euclidean norm. Our primary test statistic is the scaled outcome difference in means, $T_n(w; a) = \sqrt{n}\,\mathrm{DM}_n(w, a)$. Under $H_0$, $Y^{\mathrm{obs}} = Y(0)$ is invariant to $W$, and we write $T_{n,0}(w) = T_n(w; Y(0))$ and $V_n(w) = |T_{n,0}(w)|$.

\subsection{Imbalance Partitions and Conditional Reference Mechanisms}

To evaluate conditional performance across both discrete and continuous covariates within a unified framework, let $J_n(w) = j_n\{\Delta_n(w)\}$ be a prespecified, outcome-free summary map of the imbalance vector $\Delta_n(w)$. Its nonempty level sets induce a partition of $\mathcal{W}_n$ into  \emph{strata}:
\begin{equation}\label{eq:eval_cells}
A_{n,j} = \{ w \in \mathcal{W}_n : J_n(w) = j \}, \qquad \pi_{n,j} = \mathbb{P}_n(A_{n,j}) > 0.
\end{equation}
The form of $j_n\{\Delta_n(w)\}$ adapts naturally to the structure of the covariates:
\begin{itemize}
    \item \emph{Discrete covariates:} When $Z_i$ takes few distinct values, one can use exact-match strata by setting $j_n\{\Delta_n(w)\} = \Delta_n(w)$ .
    \item \emph{Univariate continuous covariate ($d = 1$):} Exact strata typically reduce to singletons, so $j_n\{\Delta_n(w)\}$ maps $\Delta_n(w)$ into prespecified intervals---for example, $j_n\{\Delta_n(w)\} = \mathbf{1}\{d_1 < \Delta_n(w) \le d_2\}$ for a single target band, or more generally $j_n\{\Delta_n(w)\} = j$ whenever $d_{j-1} < \Delta_n(w) \le d_j$ for cutpoints $-\infty = d_0 < d_1 < \dots < d_J = +\infty$.
    \item \emph{Multivariate continuous covariates ($d > 1$):} Coarser strata are commonly formed by partitioning a scalar imbalance summary such as the Mahalanobis distance $M_n(w)$ into design-quantile intervals:
    \begin{equation}\label{eq:mahal_quantiles}
    A_{n,j} = \{ w \in \mathcal{W}_n : a_{j-1,n} < M_n(w) \le a_{j,n} \}, \qquad -\infty = a_{0,n} < a_{1,n} < \dots < a_{J,n} = +\infty,
    \end{equation}
    which aggregates assignments with comparable overall imbalance into positive-probability strata.
\end{itemize}

For any level-$\alpha$ randomization test $\phi_n : \mathcal{W}_n \to \{0,1\}$ (where $\phi_n = 1$ indicates rejection), we define its cell-conditional size and unconditional size as
\begin{equation}\label{eq:cond_size_def}
s_{n,j}(\alpha) = \mathbb{P}_{n,0}(\phi_n(W) = 1 \mid W \in A_{n,j}), \qquad
s_n(\alpha) = \sum_{j} \pi_{n,j} s_{n,j}(\alpha) = \mathbb{P}_{n,0}(\phi_n(W) = 1),
\end{equation}
where the subscript $0$ signifies that outcomes are evaluated under $H_0$.

The strata $A_{n,j}$ should not be confused with the \emph{reference set} used by a randomization test to compute its p-value. Given an observed assignment $w^{\mathrm{obs}} \in \mathcal{W}_n$ and observed outcomes $y^{\mathrm{obs}} = Y(w^{\mathrm{obs}})$, a general randomization test compares $|T_n(w^{\mathrm{obs}}; y^{\mathrm{obs}})|$ against draws $W'$ from a reference subset $\mathcal{R}_n(w^{\mathrm{obs}}) \subseteq \mathcal{W}_n$, yielding the p-value
\[
p_n^{\mathcal{R}}(w^{\mathrm{obs}}) = \mathbb{P}_n\bigl\{ |T_n(W'; y^{\mathrm{obs}})| \ge |T_n(w^{\mathrm{obs}}; y^{\mathrm{obs}})| \,\big|\, W' \in \mathcal{R}_n(w^{\mathrm{obs}}) \bigr\}.
\]
For the unconditional FRT (UFRT), the reference set is the entire
assignment space: \(
\mathcal{R}_n(w)=\mathcal{W}_n,
\quad \forall w\in\mathcal{W}_n,
\) yielding the $p$-value $p_n^U(w)$.

Conditional FRTs (CFRTs) can construct their reference sets
from a prespecified partition of the assignment space
$\mathcal{W}_n$. A general \emph{partition CFRT} uses the stratum containing
the observed assignment as its reference set: \(
\mathcal{R}_n(w^{\mathrm{obs}}) =
A_{n,J_n(w^{\mathrm{obs}})}.\) Examples include the procedures of
\citet{zhangandzhang2023randomization}. Since the partition is fixed in advance, all assignments belonging to the same stratum share the same reference set.

Let
\[
D_{n,j}(t)
=
\mathbb{P}_{n,0}
\{V_n(W')\ge t\mid W'\in A_{n,j}\}
\]
denote the null conditional tail probability within
stratum $A_{n,j}$. Under $H_0$, the partition-CFRT
$p$-value can then be written as \( p_n^J(w) =
D_{n,J_n(w)}\{V_n(w)\}.\)

The classical \emph{exact-stratum CFRT}
\citep[e.g.,][]{Hennessy2015ACR}
is a special case in which assignments are grouped
according to their exact covariate imbalance vectors:
\[
\mathcal{R}_n(w^{\mathrm{obs}})
=
\{w'\in\mathcal{W}_n:
\Delta_n(w')=\Delta_n(w^{\mathrm{obs}})\}.
\]
This corresponds to setting $J_n(w)=\Delta_n(w)$. The strata used to assess conditional size and power need not
coincide with the reference sets used for inference.
In particular, evaluating the exact-stratum $p$-value
$p_n^{\mathrm{ex}}(w)$ over coarser strata $A_{n,j}$
does not enlarge its reference set.
If each exact imbalance stratum contains only one assignment,
then $p_n^{\mathrm{ex}}(w)\equiv 1$,
and the test never rejects.

\begin{table}[h]
\centering
\caption{Comparison of partition-based CFRTs and the
proposed approximate CFRT.}
\label{tab:three_rules}
\small
\begin{tabularx}{\textwidth}{@{}p{0.24\textwidth} p{0.31\textwidth} X@{}}
\toprule
Procedure & Reference set $\mathcal{R}_n(w)$ & Statistical role and properties \\
\midrule
\multicolumn{3}{@{}c}{
\emph{Existing partition-based CFRTs}
} \\
\addlinespace[3pt]
\quad Partition CFRT & $A_{n, J_n(w)} = \{w' : J_n(w') = J_n(w)\}$ & Exact finite-sample validity within each stratum $A_{n,j}$; coarse strata leave within-strata directional imbalance unadjusted. \\
\addlinespace[3pt]
\quad Exact-stratum CFRT & $\{w' : \Delta_n(w') = \Delta_n(w)\}$ & Special case of Partition CFRT with $J_n(w) = \Delta_n(w)$ \citep{Hennessy2015ACR}; ideal for discrete covariates, but degenerates to $\{w\}$ when covariates are continuous. \\
\midrule
\multicolumn{3}{@{}c}{\emph{Proposed approximate CFRT} (Section~\ref{sec:approx_cfrt})} \\
\addlinespace[3pt]
\quad Approximate CFRT & $\mathcal{W}_{n,\rho}(w)$ (Adjusted Mahalanobis ball given in Section~\ref{sec:approx_cfrt}) &  Proposed continuous-covariate procedure; centers reference draws directly around $\Delta_n(w)$ with controlled approximation error. \\
\bottomrule
\end{tabularx}
\end{table}
Table~\ref{tab:three_rules} compares three conditional
randomization procedures. Whereas partition-based CFRTs
construct reference sets from a prespecified partition
of the assignment space, our proposed approximate CFRT
uses an adjusted Mahalanobis ball centered on the observed
covariate imbalance.

\begin{theorem}[Finite-sample conditional validity]
\label{thm:finite_validity}
For every nonempty prespecified stratum $A_{n,j}$ of $J_n(w) = j_n\{\Delta_n(w)\}$ and every $\alpha \in [0,1]$, the partition CFRT and exact-stratum CFRT satisfy
\[
\mathbb{P}_{n,0}(p_n^J(W) \le \alpha \mid W \in A_{n,j}) \le \alpha, \qquad
\mathbb{P}_{n,0}(p_n^{\mathrm{ex}}(W) \le \alpha \mid W \in A_{n,j}) \le \alpha,
\]
and consequently $\mathbb{P}_{n,0}(p_n^J(W) \le \alpha) \le \alpha$ and $\mathbb{P}_{n,0}(p_n^{\mathrm{ex}}(W) \le \alpha) \le \alpha$. 
Moreover, if $m_{n,j} = \sup_{t \ge 0} \mathbb{P}_{n,0}(V_n(W) = t \mid W \in A_{n,j})$ denotes the probability of the maximal atom of the test statistic within $A_{n,j}$, then $0 \le \alpha - \mathbb{P}_{n,0}(p_n^J(W) \le \alpha \mid W \in A_{n,j}) \le m_{n,j}$.
\end{theorem}

By contrast, under $H_0$, the UFRT calibrates against the unconditional tail $D_n(t) = \mathbb{P}_{n,0}\{V_n(W') \ge t\}$ with attainable critical value $q_n^U(\alpha) = \min\{t \in \mathrm{supp}(V_n) : D_n(t) \le \alpha\}$. While $s_n^U(\alpha) = D_n\{q_n^U(\alpha)\} \le \alpha$ unconditionally, its conditional rejection rate on $A_{n,j}$ equals $D_{n,j}\{q_n^U(\alpha)\}$, which can deviate substantially above or below $\alpha$ whenever covariates are prognostic.

\subsection{Linear Projection Intuition and Finite-Sample Behavior}
\label{sec:linear_intuition}
To understand why covariate imbalance distorts unconditional tests in finite samples even when regression adjustment is employed, we decompose the control potential outcomes via their finite-population linear projection onto $(1, Z_i^\top)^\top$:
\begin{equation}\label{eq:fp_projection}
Y_i(0) = \bar{Y}_n(0) + (Z_i - \bar{Z}_n)^\top \gamma_n + r_i, \qquad \gamma_n = (S_{Z,n}^2)^{-1} S_{Z, Y(0), n},
\end{equation}
where $S_{Z, Y(0), n} = (n-1)^{-1}\sum_{i=1}^n (Z_i - \bar{Z}_n)\{Y_i(0) - \bar{Y}_n(0)\}$ and the finite-population residuals satisfy $\sum_{i=1}^n r_i = 0$ and $\sum_{i=1}^n Z_i r_i = 0$. Under a constant additive treatment effect $Y_i(1) = Y_i(0) + \tau$, the unadjusted difference in means and the additive OLS treatment-effect estimator $\widehat{\tau}_n^{\mathrm{ols}}(W; Y^{\mathrm{obs}})$ (from regressing $y_i^{\mathrm{obs}}$ on $1$, $W_i$, and $Z_i$) satisfy the exact finite-sample algebraic identities \citep[cf.][]{Johansson_Nordin_2022}:
\begin{equation}\label{eq:dm_ols_exact}
\mathrm{DM}_n(W, Y^{\mathrm{obs}}) = \tau + \Delta_n(W)^\top \gamma_n + \mathrm{DM}_n(W, r), \qquad
\widehat{\tau}_n^{\mathrm{ols}}(W; Y^{\mathrm{obs}}) = \tau + \frac{\mathrm{DM}_n(W, r)}{1 - M_n(W) /(n - 1)},
\end{equation}
whenever $M_n(W) < n - 1$ so that the regression design matrix is nonsingular.

Let UFRT-DM and UFRT-Reg denote the unconditional FRTs
based on the difference-in-means statistic
$\mathrm{DM}_n(W,Y^{\mathrm{obs}})$ and the OLS-adjusted
statistic $\widehat{\tau}_n^{\mathrm{ols}}(W;Y^{\mathrm{obs}})$,
respectively.

Equation~\eqref{eq:dm_ols_exact} highlights two distinct finite-sample mechanisms:
\begin{itemize}
    \item \textbf{Difference in means:} Under complete randomization, variability in $\mathrm{DM}_n(W, Y^{\mathrm{obs}})$ stems from both covariate imbalance $\Delta_n(W)^\top \gamma_n$ and residual variation $\mathrm{DM}_n(W, r)$. Conditioning on $\Delta_n(W)$ fixes the location shift $\Delta_n(W)^\top \gamma_n$ and isolates the residual contrast. Because UFRT-DM ignores this shift and uses a wider unconditional critical value, it systematically under-rejects when $|\Delta_n(W)^\top \gamma_n|$ is small and severely over-rejects when $|\Delta_n(W)^\top \gamma_n|$ is large.
    \item \textbf{OLS regression adjustment:} Regressing on $Z_i$ projects out the linear mean shift $\Delta_n(W)^\top \gamma_n$, but divides the residual contrast by $1 - M_n(W)/(n-1)$. In small samples and especially when $d$ is moderate relative to $n$, large realized values of $M_n(W)$ shrink the denominator and inflate the dispersion of $\widehat{\tau}_n^{\mathrm{ols}}$, causing UFRT-Reg to over-reject in high-imbalance strata even though this distortion vanishes as $M_n(W)/n \to 0$ in fixed-dimensional large samples.
\end{itemize}

\begin{figure}
    \centering
    \includegraphics[width=0.5\linewidth]{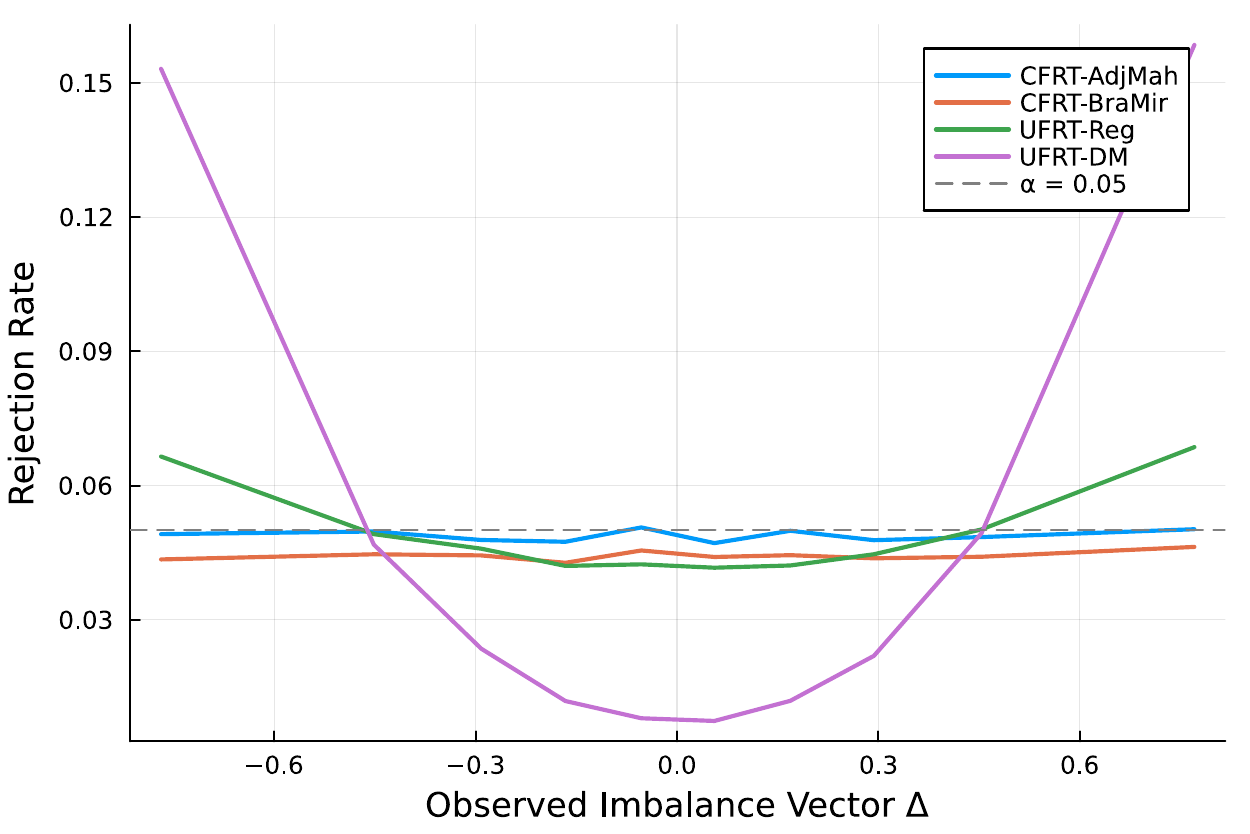}
    \caption{Fraction rejected (Size) for the unconditional Fisher randomization test (difference-in-means (UFRT-DM), and regression statistic (UFRT-Reg)) and the conditional Fisher randomization test (CFRT-AdjMah and CFRT-BraMir). Significance level $\alpha=0.05$. }
    \label{fig:illustration_size}
\end{figure}

A simple single-covariate Monte Carlo experiment illustrates these finite-sample patterns clearly. Setting $n = 20$ ($n_1 = n_0 = 10$) under $H_0$ with $Y_i(0) = Y_i(1) = Z_i + \varepsilon_i$, $Z_i \sim \mathcal{N}(0,1)$, and $\varepsilon_i \sim \mathcal{N}(0, 0.5^2)$ ($R^2 = 0.80$) across 10 fixed populations and 10,000 random assignments per population at nominal level $\alpha = 0.05$, all procedures maintain overall size near 0.05. Conditional on realized imbalance $\Delta_n(w^{\mathrm{obs}})$, however, UFRT-DM drops below 0.01 near $\Delta_n(w^{\mathrm{obs}}) = 0$ and exceeds 0.15 when $|\Delta_n(w^{\mathrm{obs}})| \ge 0.7$, while UFRT-Reg rises from roughly 0.042 near zero imbalance to nearly 0.070 in the extreme imbalance tails due to $\{1 - M_n(W)/(n-1)\}^{-1}$. By contrast, both the single-covariate \citet{Branson_Miratrix_2019} procedure and our adjusted Mahalanobis neighborhood CFRT maintain flat conditional rejection rates between 0.045 and 0.051 across the entire range of $\Delta_n(w^{\mathrm{obs}})$.

\section{Approximate CFRT via Adjusted Mahalanobis Neighborhoods}
\label{sec:approx_cfrt}
With continuous or multi-dimensional covariates, conditioning on exact covariate balance $\Delta_n(w') = \Delta_n(w^{\mathrm{obs}})$ is infeasible because the exact stratum collapses to $\{w^{\mathrm{obs}}\}$. To construct a non-degenerate reference set, \citet{Branson_Miratrix_2019} proposed accepting assignments $w'$ that satisfy both a neighborhood restriction around the observed unadjusted Mahalanobis distance, $b_L \le M_n(w') \le b_U$, and coordinatewise sign matching, $\mathrm{sign}\{\Delta_{n,k}(w')\} = \mathrm{sign}\{\Delta_{n,k}(w^{\mathrm{obs}})\}$ for all $k = 1, \dots, d$. While effective when $d = 1$ or $2$, imposing $d$ simultaneous sign constraints accepts only roughly $2^{-d}$ of candidate draws under complete randomization, rendering rejection sampling computationally prohibitive as $d$ grows. Partitioning covariates into tiers relaxes this bottleneck only partially and, as demonstrated in Section~\ref{sec:simu_lowdim}, can reintroduce conditional size inflation in high-imbalance strata.

Rather than constraining $M_n(w')$ and coordinate signs separately, we measure the direct discrepancy between a candidate imbalance $\Delta_n(w')$ and the realized imbalance $\Delta_n(w^{\mathrm{obs}})$ via the adjusted Mahalanobis distance:
\begin{equation}\label{eq:Q_def}
Q_n(w'; w^{\mathrm{obs}}) = \|B_n(w') - B_n(w^{\mathrm{obs}})\|^2 = n e_n (1 - e_n)\bigl\{\Delta_n(w') - \Delta_n(w^{\mathrm{obs}})\bigr\}^\top (S_{Z,n}^2)^{-1} \bigl\{\Delta_n(w') - \Delta_n(w^{\mathrm{obs}})\bigr\}.
\end{equation}
Any sign reversal on a covariate with non-negligible observed imbalance automatically inflates $Q_n(w'; w^{\mathrm{obs}})$, penalizing opposite-direction imbalances smoothly within a single scalar quadratic form.

To calibrate the neighborhood radius in a principled manner, note that under complete randomization $B_n(W')$ is approximately standard $d$-variate normal $\mathcal{N}_d(0, I_d)$. For a fixed standardized center $b = B_n(w^{\mathrm{obs}}) \in \mathbb{R}^d$, the squared Euclidean distance $\|B' - b\|^2$ for $B' \sim \mathcal{N}_d(0, I_d)$ follows a noncentral chi-square distribution $\chi_d^2(\|b\|^2)$ with $d$ degrees of freedom and noncentrality parameter $\|b\|^2 = M_n(w^{\mathrm{obs}})$. Given a target Gaussian acceptance probability $\rho \in (0,1)$ (such as $\rho = 0.001$), we define the calibrated radius $r_\rho(b) \ge 0$ and candidate neighborhood by
\begin{equation}\label{eq:neighborhood_def}
r_\rho(b)^2 = F_{\chi_d^2(\|b\|^2)}^{-1}(\rho), \qquad
\mathcal{W}_{n,\rho,b} = \bigl\{ w' \in \mathcal{W}_n : \|B_n(w') - b\| \le r_\rho(b) \bigr\},
\end{equation}
and set the observed reference neighborhood to $\mathcal{W}_{n,\rho}(w^{\mathrm{obs}}) = \mathcal{W}_{n,\rho, B_n(w^{\mathrm{obs}})}$. Because $r_\rho(b) \ge 0$, we always have $w^{\mathrm{obs}} \in \mathcal{W}_{n,\rho}(w^{\mathrm{obs}})$, ensuring the reference set is nonempty. Given observed outcomes $y^{\mathrm{obs}} = Y(w^{\mathrm{obs}})$, the ideal two-sided approximate CFRT $p$-value is defined as
\begin{equation}\label{eq:pA_general}
p_n^A(w^{\mathrm{obs}}) = \mathbb{P}_n\bigl\{ |T_n(W'; y^{\mathrm{obs}})| \ge |T_n(w^{\mathrm{obs}}; y^{\mathrm{obs}})| \,\big|\, W' \in \mathcal{W}_{n,\rho}(w^{\mathrm{obs}}) \bigr\}.
\end{equation}
In practice, one draws candidate assignments uniformly from $\mathcal{W}_n$ via rejection sampling until $R$ assignments satisfying $Q_n(W'; w^{\mathrm{obs}}) \le r_\rho(B_n(w^{\mathrm{obs}}))^2$ are collected to approximate~\eqref{eq:pA_general}.

Under $H_0$, $y^{\mathrm{obs}}=Y(0)$ is fixed across
all assignments. The approximate CFRT therefore has
$p$-value
\(
p_n^A(w)=H_{n,B_n(w)}\{V_n(w)\},
\) where
\[
H_{n,b}(t)
=
\mathbb{P}_{n,0}
\{V_n(W')\ge t\mid W'\in\mathcal{W}_{n,\rho,b}\},
\]
denotes the null reference tail associated with the
conditioning neighborhood centered at $b$. The conditional size within stratum $A_{n,j}$ is
\[
s_{n,j}^A(\alpha)
=
\mathbb{P}_{n,0}
\{p_n^A(W)\le\alpha\mid W\in A_{n,j}\},
\]
and the overall size  is
\(
s_n^A(\alpha)
=
\mathbb{P}_{n,0}\{p_n^A(W)\le\alpha\}.
\)
Unlike partition-based CFRTs, the conditioning
neighborhoods
$\{\mathcal{W}_{n,\rho}(w):w\in\mathcal{W}_n\}$
may overlap and therefore need not form a partition
of the assignment space.
Consequently, exact finite-sample conditional validity
is not guaranteed. The following proposition provides
a distribution-free bound on potential size distortions
within each stratum.

\begin{proposition}[Distribution-free finite-sample reference bound]
\label{prop:finite_error_bound}
For $w \in A_{n,j}$, let $e_{n,j}(w) = \sup_{t \ge 0} |H_{n, B_n(w)}(t) - D_{n,j}(t)|$ and $b_{n,j}(u) = \mathbb{P}_{n,0}(e_{n,j}(W) > u \mid W \in A_{n,j})$.
Then, for every $\alpha\in[0,1]$ and $u>0$,
\[
s_{n,j}^A(\alpha)
\le
\alpha+u+b_{n,j}(u)  \text{ and }
\left|s_{n,j}^A(\alpha)-\alpha\right|
\le
u+b_{n,j}(u)+m_{n,j}.
\]
Averaging over the strata yields
\(
s_n^A(\alpha)-\alpha
\le
u+\sum_j\pi_{n,j}b_{n,j}(u).
\)
\end{proposition}

Although Proposition~\ref{prop:finite_error_bound}
requires no asymptotic assumptions, its bounds may
be conservative because they compare the reference
distribution within a local conditioning neighborhood
with the distribution over the entire stratum $A_{n,j}$.
A sharper characterization of conditional size
distortions is obtained under finite-population
Gaussian asymptotics.

\subsection{Gaussian Limits and Explicit Neighborhood Distortion Bounds}
Evaluating conditional calibration over positive-probability imbalance strata $A_{n,j}$ enables us to establish exact limiting rejection probabilities using a joint finite-population central limit theorem \citep{li2017general}.

\begin{assumption}[Joint Gaussian approximation and regular evaluation strata]
\label{ass:joint_gaussian}
As $n \to \infty$, $e_n \to e \in (0,1)$. Under $H_0$, the joint distribution of $(T_{n,0}(W), B_n(W)) \in \mathbb{R}^{d+1}$ converges weakly to $(T_0, B)$, where
\[
T_0 = \theta^\top B + \sigma \zeta, \qquad B \sim \mathcal{N}_d(0, I_d), \qquad \zeta \sim \mathcal{N}(0,1), \qquad \zeta \perp B, \qquad \sigma > 0.
\]
Moreover, the convex-set approximation error satisfies
\begin{equation}\label{eq:dn_convex}
\psi_n = \sup_{K \subset \mathbb{R}^{d+1}\text{ convex}} \bigl|\mathbb{P}_{n,0}\{(T_{n,0}(W), B_n(W)) \in K\} - \mathbb{P}\{(T_0, B) \in K\}\bigr| \longrightarrow 0.
\end{equation}
The strata take the form $A_{n,j} = \{w \in \mathcal{W}_n : B_n(w) \in C_j\},$ or differ from such sets by events of vanishing probability, as with the empirical quantile strata in
\eqref{eq:mahal_quantiles} when the cutpoints converge. Each $C_j\subset\mathbb{R}^d$ satisfies
\(\pi_j=\mathbb{P}(B\in C_j)>0,
\text{ and }
\mathbb{P}(B\in\partial C_j)=0.
\)
\end{assumption}
The boundary condition ensures that the strata are
continuity sets of the limiting Gaussian distribution,
allowing the finite-population conditional distributions
within these strata to converge to their Gaussian counterparts.

The joint Gaussian limit in Assumption~\ref{ass:joint_gaussian}
follows under standard finite-population moment-convergence
and Lindeberg-type conditions that prevent individual units
from dominating the randomization distribution
\citep{li2017general}.

To characterize the limiting variance components,
suppose that
\[
\frac{1}{n-1}\sum_{i=1}^n
\{Y_i(0)-\bar Y_n(0)\}^2
\longrightarrow s_{Y(0)}^2,
\qquad
S_{Z,n}^2\longrightarrow\Sigma_Z\succ0,
\]
and that the finite-population residual variance
\[
S_{r,n}^2=s_{Y(0)}^2-
S_{Y(0),Z,n}(S_{Z,n}^2)^{-1}S_{Z,Y(0),n}
\longrightarrow s_r^2>0.
\]
The limiting variance components then satisfy
\[
\sigma^2=\frac{s_r^2}{e(1-e)},
\qquad
\|\theta\|^2=
\frac{s_{Y(0)}^2-s_r^2}{e(1-e)}.
\]
Consequently, the finite-population explanatory power is
\[
R^2=
\frac{\|\theta\|^2}{\sigma^2+\|\theta\|^2}
=
1-\frac{s_r^2}{s_{Y(0)}^2}
\in[0,1).
\]

In this Gaussian limit, write $m(b) = \theta^\top b$. For an independent copy $(T_0', B')$ of $(T_0, B)$, define the pointwise conditional tail $D_b(t)$ and the neighborhood reference tail $H_{\rho,b}(t)$ by
\begin{equation}\label{eq:gaussian_tails}
D_b(t) = \mathbb{P}(|m(b) + \sigma \zeta| \ge t), \qquad
E_{\rho,b}^G = \bigl\{ \|B' - b\| \le r_\rho(b) \bigr\}, \qquad
H_{\rho,b}(t) = \mathbb{P}(|T_0'| \ge t \mid E_{\rho,b}^G) = \mathbb{E}\{D_{B'}(t) \mid E_{\rho,b}^G\}.
\end{equation}
Because $\sigma > 0$, $H_{\rho,b}(t)$ is continuous and strictly decreasing on $[0,\infty)$, admitting a unique critical value $q_{\rho,\alpha}(b) = H_{\rho,b}^{-1}(\alpha)$ for any $\alpha \in (0,1)$. Denote the pointwise rejection probability at standardized imbalance $b$ by $g_{\rho,\alpha}(b) = D_b\{q_{\rho,\alpha}(b)\}$.

\begin{theorem}[Limiting conditional and overall size]
\label{thm:gaussian_size}
Under Assumption~\ref{ass:joint_gaussian}, for any fixed $\rho \in (0,1)$ and $\alpha \in (0,1)$,
\begin{align}
s_{n,j}^A(\alpha) &\longrightarrow S_{\rho,j}(\alpha) = \mathbb{E}\bigl[ D_B\{H_{\rho,B}^{-1}(\alpha)\} \,\big|\, B \in C_j \bigr], \label{eq:limit_cell_size}\\
s_n^A(\alpha) &\longrightarrow S_\rho(\alpha) = \mathbb{E}\bigl[ D_B\{H_{\rho,B}^{-1}(\alpha)\} \bigr] = \sum_j \pi_j S_{\rho,j}(\alpha). \label{eq:limit_overall_size}
\end{align}
Within the same stratum, the UFRT and partition CFRT satisfy $s_{n,j}^U(\alpha) \to D_j\{U^{-1}(\alpha)\}$ and $s_{n,j}^J(\alpha) \to \alpha$, where $U(t) = \mathbb{P}(|T_0| \ge t)$ and $D_j(t) = \mathbb{E}\{D_B(t) \mid B \in C_j\}$.
\end{theorem}

To see how the neighborhood radius affects calibration, observe that conditional on $E_{\rho,b}^G$, the reference variable $T_0'$ has the representation
\[
m(b) + \sigma \zeta' + \theta^\top U_b, \qquad U_b = (B' - b) \mid \bigl(\|B' - b\| \le r_\rho(b)\bigr), \qquad \zeta' \sim \mathcal{N}(0,1), \qquad \zeta' \perp U_b.
\]

As $\rho \downarrow 0$, $r_\rho(b) \to 0$. This forces $U_b \to 0$, eliminating the covariate projection component $\theta^\top U_b$ and recovering $D_b$ with exact conditional size $\alpha$. For fixed $\rho>0$, $U_b$ retains residual variation.
Moreover, although the conditioning ball is centered
at $b$, the Gaussian distribution within it is not
symmetric around $b$. When $b\neq 0$, assignments
with imbalance vectors closer to zero receive greater
probability weight, shifting the conditional mean
toward the origin. These effects generate a discrepancy
between $g_{\rho,\alpha}(b)$ and $\alpha$. The next two propositions provide an explicit Gaussian distortion bound and a non-asymptotic finite-sample decomposition.

\begin{proposition}[Explicit neighborhood distortion bounds]
\label{prop:distortion_bounds}
For every $b \in \mathbb{R}^d$ and $\alpha \in (0,1)$,
\begin{equation}\label{eq:distortion_identity}
g_{\rho,\alpha}(b) - \alpha = \mathbb{E}\bigl[ D_b\{q_{\rho,\alpha}(b)\} - D_{B'}\{q_{\rho,\alpha}(b)\} \,\big|\, E_{\rho,b}^G \bigr].
\end{equation}
Define the total-variation discrepancy functional
\begin{equation}\label{eq:omega_def}
\omega_\rho(b) = \mathbb{E}\left[ 2\Phi\!\left(\frac{|\theta^\top (B' - b)|}{2\sigma}\right) - 1 \,\middle|\, E_{\rho,b}^G \right], \qquad
\Omega_{\rho,j} = \mathbb{E}\{\omega_\rho(B) \mid B \in C_j\}, \qquad
\Omega_\rho = \mathbb{E}\{\omega_\rho(B)\}.
\end{equation}
Then uniformly over $\alpha \in (0,1)$,
\[
|g_{\rho,\alpha}(b) - \alpha| \le \sup_{t \ge 0} |H_{\rho,b}(t) - D_b(t)| \le \omega_\rho(b) \le \min\left\{ 1,\; \frac{\|\theta\|\, r_\rho(b)}{\sigma\sqrt{2\pi}} \right\},
\]
and consequently $|S_{\rho,j}(\alpha) - \alpha| \le \Omega_{\rho,j}$ and $|S_\rho(\alpha) - \alpha| \le \Omega_\rho$, with $\Omega_{\rho,j} \to 0$ and $\Omega_\rho \to 0$ as $\rho \downarrow 0$.
\end{proposition}

\begin{proposition}[Non-asymptotic size decomposition]
\label{prop:quantitative_decomp}
Let $\mathfrak{p}_\rho(t, b) = H_{\rho,b}(|t|)$ denote the limiting $p$-value map. Because the level sets of $\mathfrak{p}_\rho$ are nonlinear, define the conditional Kolmogorov distance
\[
\varepsilon_{n,j} = \sup_{u \in [0,1]} \bigl| \mathbb{P}_{n,0}\{\mathfrak{p}_\rho(T_{n,0}(W), B_n(W)) \le u \mid W \in A_{n,j}\} - \mathbb{P}\{\mathfrak{p}_\rho(T_0, B) \le u \mid B \in C_j\} \bigr|,
\]
with $\varepsilon_n$ defined analogously over $\mathcal{W}_n$. Whenever $\psi_n < \rho$, $\sup_{b \in \mathbb{R}^d, t \ge 0} |H_{n,b}(t) - H_{\rho,b}(t)| \le 2 \psi_n / \rho$, and
\begin{equation}\label{eq:quant_size_bound}
|s_{n,j}^A(\alpha) - \alpha| \le \Omega_{\rho,j} + \frac{2 \psi_n}{\rho} + \varepsilon_{n,j}, \qquad
|s_n^A(\alpha) - \alpha| \le \Omega_\rho + \frac{2 \psi_n}{\rho} + \varepsilon_n,
\end{equation}
where $\varepsilon_{n,j} \to 0$ and $\varepsilon_n \to 0$ as $n \to \infty$ for any fixed $\rho \in (0,1)$ under Assumption~\ref{ass:joint_gaussian}.
\end{proposition}

Proposition~\ref{prop:quantitative_decomp} highlights the
trade-off in choosing $\rho$: decreasing $\rho$ reduces
the neighborhood distortion $\Omega_{\rho,j}$, but increases
the finite-population approximation term $2\psi_n/\rho$.
In practice, $g_{\rho,\alpha}(b)$ and $S_\rho(\alpha)$
can be evaluated numerically using plug-in simulation
before conducting the test
(Appendix~\ref{app:numerical_size}).
Across a broad range of settings, $\rho=0.001$
yields negligible size distortion while remaining
computationally feasible.

\subsection{Local-Alternative Power and Shrinking Neighborhoods}
\label{sec:local_power}
To compare statistical efficiency on a non-degenerate scale, consider homogeneous local alternatives $Y_i(1) = Y_i(0) + \tau_n$ with $\tau_n = \kappa / \sqrt{n}$ for fixed $\kappa \in \mathbb{R}$. Under this sequence, the observed statistic satisfies $T_n^{\mathrm{obs}} = T_{n,0}(W) + \kappa$, while the randomization distribution freezes $y^{\mathrm{obs}} = Y(0) + (\kappa/\sqrt{n})w^{\mathrm{obs}}$. Define the shifted Gaussian tail
\[
D_{b,\kappa}(t) = \bar{\Phi}\!\left(\frac{t - m(b) - \kappa}{\sigma}\right) + \Phi\!\left(\frac{-t - m(b) - \kappa}{\sigma}\right), \qquad \bar{\Phi}(x) = 1 - \Phi(x),
\]
and let $v^2 = \sigma^2 + \|\theta\|^2$ denote the unconditional asymptotic variance of $T_0$, with $q_U = v z_{1-\alpha/2}$.

\begin{proposition}[Local power limits and neighborhood power perturbation]
\label{prop:local_power}
Under Assumption~\ref{ass:joint_gaussian}, for fixed $\rho \in (0,1)$ and fixed $\kappa \in \mathbb{R}$, 
the cell-conditional and overall powers of the approximate CFRT converge to
\[
\Pi_{\rho,j}(\kappa) = \mathbb{E}\bigl[ D_{B,\kappa}\{q_{\rho,\alpha}(B)\} \,\big|\, B \in C_j \bigr], \qquad
\Pi_\rho(\kappa) = \mathbb{E}\bigl[ D_{B,\kappa}\{q_{\rho,\alpha}(B)\} \bigr],
\]
whereas UFRT and partition CFRT converge to 
$\Pi_{U,j}(\kappa) = \mathbb{E}\{D_{B,\kappa}(q_U) \mid B \in C_j\}$ (with overall 
power $\Pi_U(\kappa) = \bar{\Phi}(z_{1-\alpha/2} - \kappa/v) + \bar{\Phi}(z_{1-\alpha/2} + \kappa/v)$) 
and $\Pi_{J,j}(\kappa) = \mathbb{E}[D_{B,\kappa}\{D_j^{-1}(\alpha)\} \mid B \in C_j]$. 
Moreover, letting $q_{0,\alpha}(b) = D_b^{-1}(\alpha)$ and $\Pi_{0,j}(\kappa) = \mathbb{E}[D_{B,\kappa}\{q_{0,\alpha}(B)\} \mid B \in C_j]$ (with overall $\Pi_0(\kappa) = \mathbb{E}[D_{B,\kappa}\{q_{0,\alpha}(B)\}]$) 
denote the zero-radius conditional method, we have
\begin{equation}\label{eq:power_perturbation}
|\Pi_{\rho,j}(\kappa) - \Pi_{0,j}(\kappa)| \le e^{\kappa^2 / (2\sigma^2)} \sqrt{\Omega_{\rho,j}}, \qquad
|\Pi_\rho(\kappa) - \Pi_0(\kappa)| \le e^{\kappa^2 / (2\sigma^2)} \sqrt{\Omega_\rho}.
\end{equation}
\end{proposition}

Comparing the second derivatives of $\Pi_0(\kappa)$ and $\Pi_U(\kappa)$ at $\kappa = 0$ yields a transparent sufficient condition on the covariate explanatory power $R^2 = \|\theta\|^2 / v^2$ under which conditioning strictly improves two-sided power for the unadjusted difference-in-means statistic.

\begin{theorem}[Sufficient condition for local power improvement]
\label{thm:power_gain}
Let $0 < \alpha < 1/2$, $c = z_{1-\alpha/2}$, and $a = z_{1-\alpha}$, where $\phi$ denotes the standard normal density. Whenever
\begin{equation}\label{eq:r2_threshold}
R^2 = \frac{\|\theta\|^2}{\sigma^2 + \|\theta\|^2} > 1 - \frac{a\phi(a)}{2c\phi(c)},
\end{equation}
there exists $\kappa_0 > 0$ such that $\Pi_0(\kappa) > \Pi_U(\kappa)$ for all $0 < |\kappa| < \kappa_0$. At nominal level $\alpha = 0.05$, the threshold in~\eqref{eq:r2_threshold} equals $1 - \frac{z_{0.95}\phi(z_{0.95})}{2z_{0.975}\phi(z_{0.975})} \approx 0.2595$.
\end{theorem}

Furthermore, if the target acceptance probability $\rho = \rho_n$ shrinks slowly with sample size 
so that the neighborhood contracts while still containing an increasing expected number of assignments, 
the approximate CFRT simultaneously achieves exact asymptotic conditional size $\alpha$ and the ideal 
conditional power limit $\Pi_{0,j}(\kappa)$---mirroring diminishing-threshold asymptotics in rerandomization \citep{WangLi2022}.

\begin{theorem}[Shrinking-neighborhood calibration and power]
\label{thm:shrinking_rho}
Suppose Assumption~\ref{ass:joint_gaussian} holds and $\rho_n$ is a deterministic sequence satisfying
\[
\rho_n \downarrow 0, \qquad \frac{\psi_n}{\rho_n} \longrightarrow 0, \qquad n \rho_n \longrightarrow \infty.
\]
Then for every fixed regular stratum $A_{n,j}$ and every $\kappa \in \mathbb{R}$,
\[
s_{n,j}^A(\alpha) \longrightarrow \alpha, \qquad \mathbb{P}_{n,\tau_n}(p_n^A(W) \le \alpha \mid W \in A_{n,j}) \longrightarrow \Pi_{0,j}(\kappa),
\]
and unconditionally $s_n^A(\alpha) \to \alpha$ and $\mathbb{P}_{n,\tau_n}(p_n^A(W) \le \alpha) \to \Pi_0(\kappa)$. Combined with Theorem~\ref{thm:power_gain}, this establishes a strict asymptotic overall power gain over UFRT-DM for small nonzero local effects under~\eqref{eq:r2_threshold} at identical asymptotic level $\alpha$.
\end{theorem}

\section{High-Dimensional Covariates and CV-Lasso Screening}
\label{sec:highdim}

Registry-based randomized controlled trials illustrate the availability
of rich baseline covariate information in routine clinical data
\citep{Frobert2013,Erlinge2017,Gotberg2017,Hofmann2017}.
A systematic review of 24 such trials reported sample sizes ranging
from 209 to 106,000 participants, illustrating that registry-supported
experiments may also operate in settings where finite-sample inference
is important \citep{Shiely2024}. For example, a recent registry-based
randomized trial involving only 62 stroke patients reported 47 baseline
variables, including demographic characteristics, comorbidities,
health-related quality of life, and unmet care needs, while randomization
was stratified only by age and sex \citep{Cadilhac2026}.

\subsection{Why Conditioning on Prognostic Covariates Matters}
To see why conditioning on all available baseline covariates may be
problematic, suppose that among the $K_n$ covariates, only a sparse
subset $S^\circ \subseteq \{1,\ldots,K_n\}$ of fixed cardinality
$d=|S^\circ|$ is genuinely prognostic for the potential outcomes.
Decompose the $K_n$-dimensional standardized Gaussian vector into
prognostic and nonprognostic coordinates,
$B'=(B_1',B_2')\in\mathbb{R}^d\times\mathbb{R}^{K_n-d}$,
with corresponding slope vector $\theta=(\theta_1,0)$.
Only the $d$-dimensional contrast
$\theta_1^\top(B_1'-b_1)$ affects the conditional distribution
of the test statistic.

However, for a fixed acceptance probability $\rho$, conditioning
on the full-dimensional neighborhood
\[
\|B_1'-b_1\|^2+\|B_2'-b_2\|^2
\le r_{\rho,K_n}(b)^2
\]
requires a larger radius than conditioning only on \( \|B_1'-b_1\|^2\le r_{\rho,d}(b_1)^2.\) Consequently, the full-dimensional neighborhood expends part of the acceptance budget on nonprognostic coordinates, potentially
leaving greater residual variation in
$\theta_1^\top(B_1'-b_1)$ and increasing the neighborhood
distortion $\Omega_\rho$.

This problem is particularly relevant in registry-based experiments,
as illustrated above, but may also arise in other settings, such as
pragmatic trials with extensive baseline information. Even when $K_n<n-1$,
so that the full sample covariance matrix $S_{Z,n}^2$ can be
invertible, conditioning on all covariates may compromise
approximation accuracy. When $K_n > n-1$, the covariance matrix
is necessarily singular, making ordinary full-dimensional
Mahalanobis conditioning infeasible. Screening for prognostic
covariates before constructing the reference neighborhood can
mitigate both problems.

\subsection{High-Dimensional Approximate CFRT Algorithm}
For any subset $S \subseteq \{1, \dots, K_n\}$ of size $|S| \ge 1$ with nonsingular $S_{Z_S, n}^2$, define the subset imbalance $\Delta_{n,S}(w) = \mathrm{DM}_n(w, Z_{\cdot, S})$, standardized imbalance $B_{n,S}(w) = \sqrt{n e_n (1-e_n)} (S_{Z_S, n}^2)^{-1/2} \Delta_{n,S}(w)$, discrepancy $Q_{n,S}(w'; w) = \|B_{n,S}(w') - B_{n,S}(w)\|^2$, and reference neighborhood
\begin{equation}\label{eq:subset_neighborhood}
\mathcal{W}_{n,\rho}(w; S) = \bigl\{ w' \in \mathcal{W}_n : Q_{n,S}(w'; w) \le r_{\rho, |S|}(B_{n,S}(w))^2 \bigr\}, \qquad r_{\rho, |S|}(b)^2 = F_{\chi_{|S|}^2(\|b\|^2)}^{-1}(\rho),
\end{equation}
with convention $\mathcal{W}_{n,\rho}(w; \varnothing) = \mathcal{W}_n$ if $S$ is empty (or if $S_{Z_S,n}^2$ is singular). Given a subset $S$, the ideal reference $p$-value is
\[
p_n(w^{\mathrm{obs}}; S) = \mathbb{P}_n\bigl\{ |T_n(W'; y^{\mathrm{obs}})| \ge |T_n(w^{\mathrm{obs}}; y^{\mathrm{obs}})| \,\big|\, W' \in \mathcal{W}_{n,\rho}(w^{\mathrm{obs}}; S) \bigr\}.
\]

We propose the following four-step data-driven procedure (\textbf{CFRT-RS}):
\begin{enumerate}[label=\textbf{Step \arabic*:}, leftmargin=*]
    \item \textbf{Armwise restricted CV-Lasso.} %Common-scale preprocessing and armwise..,Place all candidate covariates $Z_1, \dots, Z_n$ on fixed, common scales across the pooled full sample $\{1, \dots, n\}$ prior to inspecting treatment assignments. 
    Within each treatment arm $w \in \{0,1\}$ separately, run squared-loss cross-validation (CV) over a prespecified penalty grid contained in $[\underline{\lambda}_n, \overline{\lambda}_n]$ to select $\widehat{\lambda}_w \in [\underline{\lambda}_n, \overline{\lambda}_n]$, and refit the Lasso with an unpenalized intercept on the entire arm $\{i : W_i^{\mathrm{obs}} = w\}$:
    \begin{equation}\label{eq:arm_lasso}
    \bigl(\widehat{a}_w(\lambda), \widehat{\beta}_w(\lambda)\bigr) \in \arg\min_{a \in \mathbb{R},\, \beta \in \mathbb{R}^{K_n}} \left\{ \frac{1}{2 n_w} \sum_{i : W_i^{\mathrm{obs}} = w} \bigl(y_i^{\mathrm{obs}} - a - Z_i^\top \beta\bigr)^2 + \lambda \|\beta\|_1 \right\},
    \end{equation}
    evaluated at $\lambda = \widehat{\lambda}_w$. Form the selected support as the union of active sets across both arms:
    \[
    \widehat{S}_n = \widehat{S}_{n,0} \cup \widehat{S}_{n,1}, \qquad \widehat{S}_{n,w} = \bigl\{ k \in \{1, \dots, K_n\} : |\widehat{\beta}_{w,k}(\widehat{\lambda}_w)| > 0 \bigr\}.
    \]
    \item \textbf{Selected-covariate imbalance calculation.} Extract the submatrix of selected covariates $Z_{\cdot, \widehat{S}_n}$, compute the observed standardized imbalance $B_{n, \widehat{S}_n}(w^{\mathrm{obs}})$, and evaluate the noncentral chi-square threshold $r_{\rho, |\widehat{S}_n|}(B_{n, \widehat{S}_n}(w^{\mathrm{obs}}))^2$ for target acceptance rate $\rho$.
    \item \textbf{Rejection sampling on the reduced neighborhood.} Draw candidate assignments $W' \sim \mathrm{Unif}(\mathcal{W}_n)$ independently until $R$ accepted assignments satisfying $Q_{n, \widehat{S}_n}(W'; w^{\mathrm{obs}}) \le r_{\rho, |\widehat{S}_n|}(B_{n, \widehat{S}_n}(w^{\mathrm{obs}}))^2$ are obtained. The choice of $R$ balances Monte Carlo precision against
computational cost, which also depends on the acceptance
probability $\rho$. For example, with $\rho=0.001$ and
$R=200$, the expected number of candidate assignments is about 
$R/\rho=200{,}000$, a computationally manageable number.   
    \item \textbf{Conditional $p$-value evaluation.} Compute the two-sided difference-in-means randomization $p$-value over the accepted draws (approximating $p_n^L(w^{\mathrm{obs}}) = p_n(w^{\mathrm{obs}}; \widehat{S}_n)$) and reject $H_0$ if it does not exceed $\alpha$.
\end{enumerate}

\subsection{Conditional Oracle Coupling and Uniform Support Recovery}
We next examine how estimating the prognostic covariate
set $S^\circ$ from observed outcomes affects inference.
Let $p_n^\circ(w)=p_n(w;S^\circ)$ denote the oracle
approximate CFRT, which applies the same conditioning
rule~\eqref{eq:subset_neighborhood} using the true
support $S^\circ$.

Define the exact support-recovery event \(
\mathcal{E}_n^{\mathrm{sel}} =\{\widehat S_n=S^\circ\}.\) Whenever the selected support equals the true support,
the proposed and oracle procedures use identical
reference sets and therefore produce identical
$p$-values:
\(\mathcal{E}_n^{\mathrm{sel}}
\implies p_n^L(W)=p_n^\circ(W).\)
When Monte Carlo reference distributions are used,
the same draws are employed for both procedures. This coupling yields a general bound on the difference between their conditional rejection probabilities.

\begin{theorem}[Conditional oracle transfer]
\label{thm:oracle_transfer}
Suppose that, under a constant treatment effect $\tau$,
\[
\mathbb{P}_{n,\tau}
\bigl((\mathcal{E}_n^{\mathrm{sel}})^c\bigr)
\leq\eta_{n,\tau}.
\]
Then, for any subset $A_n\subseteq\mathcal W_n$
with $\mathbb P_n(A_n)>0$,

\begin{multline}\label{eq:oracle_transfer}
\sup_{\alpha\in[0,1]}
\Bigl|
\mathbb{P}_{n,\tau}
\bigl(p_n^L(W)\leq\alpha\mid W\in A_n\bigr)
-
\mathbb{P}_{n,\tau}
\bigl(p_n^\circ(W)\leq\alpha\mid W\in A_n\bigr)
\Bigr|  \\
\leq
\mathbb{P}_{n,\tau}
\bigl((\mathcal E_n^{\mathrm{sel}})^c
\mid W\in A_n\bigr)
\leq
\min\left\{
1,\frac{\eta_{n,\tau}}{\mathbb P_n(A_n)}
\right\}.
\end{multline}
Taking $A_n=\mathcal W_n$ bounds the discrepancy
in overall size ($\tau=0$) and power ($\tau\neq0$)
by $\eta_{n,\tau}$.
\end{theorem}

Theorem~\ref{thm:oracle_transfer} shows that the proposed
CFRT inherits the oracle's conditional size and power
properties as the probability of incorrect support
selection vanishes. For strata whose probabilities
are bounded away from zero, consistent support recovery
is sufficient for asymptotic oracle equivalence.
% For increasingly rare strata, however, the selection
% error probability must vanish faster than the
% probability of the stratum itself.
For increasingly rare strata, a sufficient condition for asymptotic oracle equivalence is that the selection error probability vanishes faster than the stratum probability.

We next establish non-asymptotic exponential bounds on
$\eta_{n,\tau}$ under complete randomization, without
imposing a stochastic model for the potential outcomes.
For any deterministic array $f=(f_1,\ldots,f_n)$,
let $\langle f\rangle_n=n^{-1}\sum_{i=1}^n f_i$
denote its finite-population average.

Consider a sequence of fixed finite populations satisfying
the sparse representation
\begin{equation}\label{eq:sparse_fp}
Y_i(0)=a^\circ+Z_i^\top\beta^\circ+r_i^\circ,
\qquad
Y_i(1)=Y_i(0)+\tau_n,
\qquad
\mathrm{supp}(\beta^\circ)=S^\circ,
\qquad
|S^\circ|=d,
\end{equation}
where $d\geq1$ is fixed, while the number of candidate
covariates $K_n$ may increase with $n$.

To state the support-recovery conditions, define
the augmented covariate vector
$\tilde Z_i=(1,Z_i^\top)^\top\in\mathbb R^{K_n+1}$,
with coordinates indexed from $0$ to $K_n$.
The oracle index set is
$\tilde S^\circ=\{0\}\cup S^\circ$,
with cardinality $m=d+1$.

Let
\[
G=\langle\tilde Z_i\tilde Z_i^\top\rangle_n,
\qquad
\mu_n=\langle\tilde Z_i r_i^\circ\rangle_n
\]
denote the finite-population Gram matrix and
residual-covariate score vector, respectively.
For matrices, $\|\cdot\|_\infty$ denotes the
maximum absolute row sum; for vectors, it denotes
the maximum absolute entry.

\begin{assumption}[Uniform finite-population design and signal conditions]
\label{ass:lasso_fp}
There exist constants $\epsilon \in (0, 1/2)$, $M \ge 1$, $H < \infty$, $L < \infty$, $\gamma \in (0, 1]$, and $b_0 > 0$, independent of $n$ and $K_n$, such that for all sufficiently large $n$:
\begin{enumerate}[label=(\roman*)]
    \item \textbf{Balanced arm proportions:} $\epsilon \le e_n \le 1 - \epsilon$.
    \item \textbf{Uniform fourth moments:} $\max_{0 \le k \le K_n} \langle \tilde{Z}_{ik}^4 \rangle_n \le M$ and $\langle (r_i^\circ)^4 \rangle_n \le M$.
    \item \textbf{Active Gram invertibility:} $G_{\tilde{S}^\circ\tilde{S}^\circ}$ is invertible with $\|G_{\tilde{S}^\circ\tilde{S}^\circ}^{-1}\|_\infty \le H$.
    \item \textbf{Irrepresentability margin:} Defining $\Gamma_k = G_{k,\tilde{S}^\circ} G_{\tilde{S}^\circ\tilde{S}^\circ}^{-1}$ and $v_{\tilde{S}^\circ} = (0, \mathrm{sign}(\beta_{S^\circ}^\circ)^\top)^\top$,
    \[
    \max_{k \notin \tilde{S}^\circ} \|\Gamma_k\|_1 \le L, \qquad \max_{k \notin \tilde{S}^\circ} |\Gamma_k v_{\tilde{S}^\circ}| \le 1 - \gamma.
    \]
    \item \textbf{Beta-min signal strength:} $\min_{k \in S^\circ} |\beta_k^\circ| \ge b_0$.
\end{enumerate}
\end{assumption}

\begin{assumption}[Penalty bounds and population score control]
\label{ass:penalty_interval}
With $c_q = \frac{\gamma}{4(L+2)}$, $\delta_G = \min\bigl\{\frac{1}{2mH}, \frac{\gamma}{8mH(1+L)}\bigr\}$, and $\lambda_* = \frac{b_0}{4H(1+c_q)}$, the candidate penalty interval $[\underline{\lambda}_n, \overline{\lambda}_n]$ satisfies
\begin{equation}\label{eq:penalty_cond}
0 < \underline{\lambda}_n \le \overline{\lambda}_n \le \lambda_*, \qquad \|\mu_n\|_\infty \le \frac{c_q}{2} \underline{\lambda}_n.
\end{equation}
\end{assumption}

% \begin{remark}[Interpretation of the finite-population score condition]
% Assumption~\ref{ass:lasso_fp}(iv) is the finite-population analogue of the classical irrepresentability condition for Lasso model selection \citep{ZhaoYu2006}. In~\eqref{eq:penalty_cond}, choosing $a^\circ$ so that $\langle r^\circ \rangle_n = 0$ sets $\mu_{n,0} = 0$, while $\|\mu_n\|_\infty \le (c_q/2)\underline{\lambda}_n$ requires finite-population correlations between $r^\circ$ and candidate covariates to remain dominated by the penalty floor. For example, if the finite population is drawn from a super-population in which noise covariates are orthogonal to $r^\circ$ with sub-Gaussian tails, then $\|\mu_n\|_\infty = O_{\mathbb{P}}(\sqrt{\log K_n / n})$, which naturally satisfies~\eqref{eq:penalty_cond} with high probability under the standard penalty scaling below.
% \end{remark}

Using an independent-Bernoulli exponential-tilting concentration inequality tailored to sampling without replacement (Lemma~\ref{lem:sampling_conc} in Appendix~\ref{app:highdim_proofs}), we establish uniform support recovery across the entire penalty interval $[\underline{\lambda}_n, \overline{\lambda}_n]$ simultaneously, which directly covers range-restricted squared-loss cross-validation \citep[cf.][]{Chetverikov2021}.

\begin{theorem}[Uniform support recovery and restricted CV-Lasso]
\label{thm:uniform_lasso}
Under Assumptions~\ref{ass:lasso_fp} and~\ref{ass:penalty_interval}, there exist positive constants $C_1, C_2, c_1, c_2$ depending only on $(\epsilon, M, d, H, L, \gamma)$ such that the probability under complete randomization that either arm fails to recover the exact support $S^\circ$ (with correct active signs and a unique minimizer) for at least one $\lambda \in [\underline{\lambda}_n, \overline{\lambda}_n]$ is bounded by
\begin{equation}\label{eq:eta_bound}
\eta_n^\star = C_1 (K_n + 1) e^{-c_1 n \underline{\lambda}_n^2} + C_2 (K_n + 1) e^{-c_2 n}.
\end{equation}
On the complementary event, every $\lambda \in [\underline{\lambda}_n, \overline{\lambda}_n]$ 
satisfies $\|\widehat{\beta}_w(\lambda) - \beta^\circ\|_\infty \le 2H(1+c_q)\lambda$ and $\|\widehat{\beta}_w(\lambda) - \beta^\circ\|_1 \le 2dH(1+c_q)\lambda$ for $w \in \{0,1\}$. 
Consequently, in Step~1 of CFRT-RS, for any measurable cross-validation rule selecting $\widehat{\lambda}_w \in [\underline{\lambda}_n, \overline{\lambda}_n]$, we have $\mathbb{P}_{n,0}(\widehat{S}_n \neq S^\circ) \le \eta_n := \min\{1, \eta_n^\star\}$.
%without incurring any union-bound factor in the number of CV grid points or requiring fold-level support recovery.
\end{theorem}

In particular, setting $\underline{\lambda}_n = A_0 \sqrt{L_n / n}$ and $\overline{\lambda}_n = B_0 \sqrt{L_n / n}$ with $L_n = \log(2K_n) + \log n$, $B_0 \ge A_0$, $c_1 A_0^2 > 1$, and $\log K_n = o(n)$ ensures $\overline{\lambda}_n \to 0$ and $\eta_n \to 0$ whether $K_n$ is fixed or diverges sub-exponentially in $n$. Unlike high-dimensional regression adjustment inside the test statistic \citep{Bloniarz2016, wager_high-dimensional_2016}, which requires controlling fitted-coefficient remainders of order $d \log K_n / \sqrt{n}$, our coupling approach uses Lasso solely to identify the conditioning neighborhood and avoids extra sparsity-rate penalties once $\eta_n \to 0$.

Furthermore, because Step~1 includes unpenalized arm-specific intercepts and uses fixed common covariate scales, shifting all treated outcomes by a constant $\tau$ simply shifts $\widehat{a}_1(\lambda)$ by $\tau$ while leaving all training and validation residuals unchanged.

\begin{proposition}[Translation invariance along homogeneous alternatives]
\label{prop:cv_invariance}
Suppose cross-validation folds are coupled identically across $\tau \in \mathbb{R}$, and the penalty grid and covariate scales are fixed prior to armwise fitting. Then for every assignment $W \in \mathcal{W}_n$ and every $\tau \in \mathbb{R}$,
\[
\widehat{S}_n\bigl(W; Y(0) + \tau W\bigr) = \widehat{S}_n\bigl(W; Y(0)\bigr).
\]
Consequently, the selection-failure probability $\mathbb{P}_{n,\tau}(\widehat{S}_n \neq S^\circ)$ is invariant to $\tau$, and the bound $\eta_n$ in Theorem~\ref{thm:uniform_lasso} governs both null size and homogeneous-alternative power.
\end{proposition}

\subsection{Combined Size and Power Guarantees}
Combining Proposition~\ref{prop:quantitative_decomp}, Proposition~\ref{prop:local_power}, Theorem~\ref{thm:oracle_transfer}, Theorem~\ref{thm:uniform_lasso}, and Proposition~\ref{prop:cv_invariance} yields unified non-asymptotic and asymptotic guarantees for CFRT-RS.

\begin{corollary}[Total conditional size and local power transfer]
\label{cor:combined_guarantees}
Suppose the oracle support covariates $Z_{\cdot, S^\circ}$ satisfy Assumption~\ref{ass:joint_gaussian} (with stratum $A_{n,j}$ defined on $B_{n,S^\circ}(W)$) and Assumptions~\ref{ass:lasso_fp}--\ref{ass:penalty_interval} hold. Then for fixed $\rho > \psi_n$:
\begin{enumerate}[label=(\roman*)]
    \item \textbf{Conditional and overall size:} The conditional size $s_{n,j}^L(\alpha) = \mathbb{P}_{n,0}(p_n^L(W) \le \alpha \mid W \in A_{n,j})$ satisfies
    \begin{equation}\label{eq:total_size_bound}
    |s_{n,j}^L(\alpha) - \alpha| \le \Omega_{\rho,j} + \frac{2 \psi_n}{\rho} + \varepsilon_{n,j} + \min\left\{ 1,\; \frac{\eta_n}{\pi_{n,j}} \right\},
    \end{equation}
    and the overall size satisfies $|s_n^L(\alpha) - \alpha| \le \Omega_\rho + 2\psi_n/\rho + \varepsilon_n + \eta_n$.
    \item \textbf{Preservation of local power gains:} Under $\tau_n = \kappa / \sqrt{n}$, let $\Gamma(\kappa) = \Pi_0(\kappa) - \Pi_U(\kappa)$ denote the ideal conditional power gain over UFRT-DM. Then the overall power $\Pi_n^L(\kappa) = \mathbb{P}_{n,\tau_n}(p_n^L(W) \le \alpha)$ satisfies
    \begin{equation}\label{eq:total_power_bound}
    \Pi_n^L(\kappa) - \Pi_n^U(\kappa) \ge \Gamma(\kappa) - e^{\kappa^2 / (2\sigma^2)}\sqrt{\Omega_\rho} - \eta_n - \varepsilon_n^{\mathrm{pow}},
    \end{equation}
    where $\varepsilon_n^{\mathrm{pow}} \to 0$ collects the fixed-$\rho$ finite-population approximation remainders of the oracle CFRT and UFRT-DM. Moreover, if $\rho = \rho_n$ shrinks as in Theorem~\ref{thm:shrinking_rho} and $\eta_n \to 0$, then $s_{n,j}^L(\alpha) \to \alpha$ and $\mathbb{P}_{n,\tau_n}(p_n^L(W) \le \alpha \mid W \in A_{n,j}) \to \Pi_{0,j}(\kappa)$ on strata $A_{n,j}$.
\end{enumerate}
\end{corollary}

\section{Monte Carlo Simulations}
\label{sec:simulations}

We evaluate the finite-sample size and power of our proposed methods across two simulation studies: a low-dimensional benchmark ($n = 50, K = 6$) comparing our neighborhood rule directly against the sign-constrained procedures of \citet{Branson_Miratrix_2019}, and a high-dimensional study ($n = 50, K \in \{18, 30\}$) assessing CV-Lasso screening under continuous and discrete outcomes.

\subsection{Low-Dimensional Comparison}
\label{sec:simu_lowdim}
Consider a completely randomized experiment with $n = 50$ ($n_1 = n_0 = 25$) and $K = 6$ baseline covariates drawn from $Z_i \sim \mathcal{N}_6(0, \Sigma)$, where $\Sigma = \mathrm{diag}(A, A, A)$ is block-diagonal with $2\times 2$ blocks $A = \bigl(\begin{smallmatrix} 1 & 0.5 \\ 0.5 & 1 \end{smallmatrix}\bigr)$. Potential outcomes follow the linear model
\[
Y_i(w) = Z_i^\top \beta + \sigma e_i + \tau w, \qquad \beta = (1, 1, 0, 0, 0, 0)^\top / \sqrt{6}, \qquad e_i \sim \mathcal{N}(0,1), \qquad w \in \{0,1\},
\]
with $e_i \perp Z_i$. Because $\beta^\top \Sigma \beta = 0.5$, setting $\sigma^2 \in \{0.25, 1\}$ yields population $R^2 = 2/3$ and $R^2 = 1/3$, respectively, which we pair with $\tau \in \{0, 0.4, 0.8\}$ at nominal level $\alpha = 0.05$. We generate 10 independent finite populations and draw 5,000 observed assignments $w^{\mathrm{obs}}$ within each population (50,000 total experiments per scenario), holding $\{Z_i, e_i\}_{i=1}^n$ and the observed assignments common across all methods.

Without variable selection, we combine four reference mechanisms with two test statistics---unadjusted difference in means (\textbf{DM}) and the unstudentized additive OLS treatment coefficient (\textbf{Reg})---yielding eight tests:
\begin{itemize}
    \item \textbf{BM1-DM / BM1-Reg:} Single-tier sign-constrained Mahalanobis neighborhood \citep{Branson_Miratrix_2019} on all 6 covariates with quantile width $h = 0.1$ (effective acceptance rate $\approx 0.1 \times 2^{-6} \approx 0.00156$).
    \item \textbf{BM3-DM / BM3-Reg:} Three-tier sign-constrained procedure grouping $\{1,2\}$, $\{3,4\}$, and $\{5,6\}$ with per-tier width $h_t = 0.1^{1/3} \approx 0.4642$, relaxing the single-tier acceptance bottleneck.
    \item \textbf{CFRT-DM / CFRT-Reg:} Proposed adjusted Mahalanobis neighborhood~\eqref{eq:neighborhood_def} on all 6 covariates with $\rho = 0.001$.
    \item \textbf{UFRT-DM / UFRT-Reg:} Complete randomization over $\mathcal{W}_n$.
\end{itemize}
Within each population, assignments are divided into
five strata ($Q_1$--$Q_5$) based on quintiles of the
six-dimensional unadjusted Mahalanobis distance $M_n(w)$,
with $Q_1$ representing the most balanced assignments
and $Q_5$ the most imbalanced.

\begin{table}[htbp]
\centering
\caption{Low-dimensional simulation ($n=50, K=6$): Overall rejection rates (\%). Columns with $\tau=0$ report empirical size; columns with $\tau > 0$ report power, averaged equally across 10 finite populations.}
\label{tab:lowdim_overall}
\small\setlength{\tabcolsep}{8pt}
\begin{tabular}{@{}lrrrrrr@{}}
\toprule
&\multicolumn{3}{c}{$\sigma^2=0.25$ ($R^2=2/3$)} &\multicolumn{3}{c}{$\sigma^2=1$ ($R^2=1/3$)}\\
\cmidrule(lr){2-4}\cmidrule(l){5-7}
Method & $\tau=0$ & $\tau=0.4$ & $\tau=0.8$ & $\tau=0$ & $\tau=0.4$ & $\tau=0.8$\\
\midrule
BM1-DM   & 4.89 & 48.72 & 90.81 & 5.04 & 22.72 & 65.86 \\
BM3-DM   & 4.85 & 53.94 & 91.47 & 5.07 & 23.74 & 67.91 \\
CFRT-DM  & 4.19 & 56.67 & 93.08 & 4.90 & 24.13 & 69.19 \\
UFRT-DM  & 4.99 & 35.65 & 89.68 & 4.97 & 20.34 & 61.71 \\
\addlinespace[4pt]
BM1-Reg  & 4.92 & 75.84 & 99.97 & 4.92 & 26.47 & 75.84 \\
BM3-Reg  & 5.04 & 76.32 & 99.98 & 5.04 & 26.62 & 76.32 \\
CFRT-Reg & 5.08 & 76.50 & 99.98 & 5.08 & 26.96 & 76.50 \\
UFRT-Reg & 4.94 & 75.66 & 99.98 & 4.94 & 26.10 & 75.66 \\
\bottomrule
\end{tabular}
\vspace{4pt}
\begin{minipage}{0.96\linewidth}
\footnotesize \textit{Note:} Because $\{Z_i, e_i\}_{i=1}^n$ and observed assignments are held fixed across scenarios and additive OLS projects out $Z_i^\top \beta$ exactly as in~\eqref{eq:dm_ols_exact}, the randomization $p$-values of the Reg procedures depend solely on the signal-to-noise ratio $\tau/\sigma$; consequently, the Reg entries at $(\sigma^2=0.25, \tau=0)$ and $(\sigma^2=0.25, \tau=0.4)$ match those at $(\sigma^2=1, \tau=0)$ and $(\sigma^2=1, \tau=0.8)$ identically.
\end{minipage}
\end{table}

\begin{table}[htbp]
\centering
\caption{Low-dimensional simulation ($n=50, K=6$): Overall and imbalance-stratified empirical size (\%).}
\label{tab:lowdim_size_quintiles}
\small\setlength{\tabcolsep}{8pt}
\begin{tabular}{@{}lrrrrrr@{}}
\toprule
Method & Overall & $Q_1$ & $Q_2$ & $Q_3$ & $Q_4$ & $Q_5$ \\
\midrule
\multicolumn{7}{@{}l}{\textit{DGP 1: $\sigma^2=0.25$, $R^2=2/3$, $\tau=0$}} \\
\addlinespace[2pt]
BM1-DM   & 4.89 & 4.62 & 5.05 & 4.83 & 5.06 &  4.91 \\
BM3-DM   & 4.85 & 3.49 & 3.99 & 4.02 & 4.90 &  7.91 \\
CFRT-DM  & 4.19 & 3.68 & 4.05 & 4.02 & 4.28 &  4.94 \\
UFRT-DM  & 4.99 & 0.76 & 2.19 & 3.81 & 6.30 & 12.05 \\
\addlinespace[3pt]
BM1-Reg  & 4.92 & 4.67 & 5.10 & 4.86 & 4.84 &  5.13 \\
BM3-Reg  & 5.04 & 4.56 & 5.03 & 4.70 & 5.02 &  5.93 \\
CFRT-Reg & 5.08 & 4.56 & 5.05 & 4.89 & 5.18 &  5.76 \\
UFRT-Reg & 4.94 & 3.77 & 4.63 & 4.77 & 5.20 &  6.40 \\
\midrule
\multicolumn{7}{@{}l}{\textit{DGP 2: $\sigma^2=1$, $R^2=1/3$, $\tau=0$}} \\
\addlinespace[2pt]
BM1-DM   & 5.04 & 4.64 & 5.26 & 5.05 & 5.15 &  5.12 \\
BM3-DM   & 5.07 & 4.27 & 4.81 & 4.88 & 5.10 &  6.33 \\
CFRT-DM  & 4.90 & 4.31 & 4.87 & 4.85 & 5.11 &  5.39 \\
UFRT-DM  & 4.97 & 2.47 & 3.76 & 4.23 & 5.83 &  8.67 \\
\addlinespace[3pt]
BM1-Reg  & 4.92 & 4.67 & 5.10 & 4.86 & 4.84 &  5.13 \\
BM3-Reg  & 5.04 & 4.56 & 5.03 & 4.70 & 5.02 &  5.93 \\
CFRT-Reg & 5.08 & 4.56 & 5.05 & 4.89 & 5.18 &  5.76 \\
UFRT-Reg & 4.94 & 3.77 & 4.63 & 4.77 & 5.20 &  6.40 \\
\bottomrule
\end{tabular}
\end{table}

Tables~\ref{tab:lowdim_overall} and~\ref{tab:lowdim_size_quintiles} summarize the low-dimensional comparison and highlight three key takeaways:
\begin{enumerate}[label=(\arabic*)]
    \item \textbf{Higher DM power without high-imbalance size inflation:} CFRT-DM attains the highest overall power among all four DM-based tests across every alternative scenario (for example, 56.67\% versus 48.72\% for BM1-DM, 53.94\% for BM3-DM, and 35.65\% for UFRT-DM when $R^2 = 2/3, \tau = 0.4$). Under $H_0$ with strong prognostic covariates ($R^2 = 2/3$), UFRT-DM escalates sharply from 0.76\% in $Q_1$ to 12.05\% in $Q_5$. Relaxing BM1 into three tiers (BM3-DM) improves power relative
to BM1-DM, but at the cost of allowing greater imbalance in
the prognostic covariates $\{1,2\}$, with the $Q_5$ rejection
rate reaching 7.91\%. By contrast, CFRT-DM controls $Q_5$ rejection at 4.94\% while displaying mild conservatism in $Q_1$--$Q_4$ (4.19\% overall), reflecting the residual six-dimensional ball dispersion retained when four noise covariates are conditioned on without variable screening.
    \item \textbf{Finite-sample stabilization of regression adjustment:} Even with $K = 6$, UFRT-Reg exhibits monotonic conditional size drift from 3.77\% in $Q_1$ to 6.40\% in $Q_5$ due to the random denominator $1 - M_n(W)/(n-1)$ in~\eqref{eq:dm_ols_exact}. Conditioning on covariate balance compresses this $Q_1$--$Q_5$ spread while achieving slightly higher or indistinguishable power.
    \item \textbf{Dimensionality barrier of coordinatewise sign constraints:} Whereas BM1 remains computationally manageable at $K = 6$ ($2^{-6} \approx 1/64$), at $K = 18$ or $K = 30$ the sign-matching probability under complete randomization plunges to $2^{-18} \approx 3.8 \times 10^{-6}$ and $2^{-30} \approx 9.3 \times 10^{-10}$, rendering single-tier sign constraints intractable in higher dimensions.
\end{enumerate}

\subsection{High-Dimensional Simulation with Covariate Screening}
\label{sec:simu_highdim}
We next examine $n = 50$ ($n_1 = n_0 = 25$) with $K \in \{18, 30\}$ candidate covariates generated from $Z_i \sim \mathcal{N}_K(0, \Sigma)$ in correlated pairs ($\Sigma_{jj} = 1$, $\Sigma_{2\ell-1, 2\ell} = \Sigma_{2\ell, 2\ell-1} = 0.5$, and $0$ otherwise). The true coefficient vector $\beta^\circ \in \mathbb{R}^K$ sets $\beta_j^\circ = 1/\sqrt{K}$ for $j \le \lfloor K/3 \rfloor$ (so $d = 6$ when $K = 18$ and $d = 10$ when $K = 30$) and $\beta_j^\circ = 0$ otherwise. We study both continuous and discrete outcomes with idiosyncratic noise $\varepsilon_i \sim \mathcal{N}(0, \sigma_\varepsilon^2)$ for $\sigma_\varepsilon^2 \in \{1, 0.5^2\}$ (corresponding to latent $R^2 \approx 0.33$ and $R^2 \approx 0.67$):
\begin{itemize}
    \item \textbf{Continuous outcomes:} $Y_i(0) = Z_i^\top \beta^\circ + \varepsilon_i$ and $Y_i(1) = Y_i(0) + \tau$, with $\tau \in \{0, 0.4, 0.8\}$.
    \item \textbf{Discrete outcomes:} $Y_i(0) = \mathbf{1}\{Z_i^\top \beta^\circ + \varepsilon_i \ge 0\}$ and $Y_i(1) = \mathbf{1}\{Z_i^\top \beta^\circ  + \varepsilon_i \ge 0\}+ \tau$, with $\tau \in \{0, 0.4\}$.
\end{itemize}

Across 10 independent finite populations and 5,000 observed assignments per population (50,000 replications per scenario at $\alpha = 0.05$), we evaluate six randomization tests using $R = 200$ reference draws (with target acceptance probability $\rho = 0.001$ for the CFRT procedures):
\begin{description}[style=sameline, leftmargin=3.1cm, font=\bfseries]
    \item[CFRT-RS:] Proposed approximate CFRT using DM and CV-Lasso selected covariates $\widehat{S}_n$.
    \item[CFRT-Orc:] Oracle approximate CFRT using DM and the true prognostic support $S^\circ$.
    \item[UFRT-DM:] Unconditional FRT using the difference-in-means statistic.
    \item[UFRT-Reg:] Unconditional FRT using OLS regression adjustment on all $K$ covariates.
    \item[UFRT-OrcReg:] Oracle unconditional FRT using OLS adjustment on the true support $S^\circ$.
    \item[UFRT-Lasso:] Unconditional FRT using OLS adjustment on Lasso-selected covariates, where CV-Lasso is re-estimated for every candidate draw $W'$ using $(W', y^{\mathrm{obs}})$.
\end{description}
To evaluate conditional calibration across a common design summary, rejection rates are reported overall and within quintiles $Q_1$--$Q_5$ of the full-covariate observed Mahalanobis distance $M_n(w^{\mathrm{obs}})$.

\paragraph{Continuous-outcome results.}
Tables~\ref{tab:Size_linear} and~\ref{tab:Power_linear} report empirical size and power for continuous outcomes (null rejection rates exceeding 0.052---the upper 95\% binomial confidence bound over 50,000 replications---are highlighted in bold). Although all six procedures control unconditional size near 0.05, unconditional tests suffer from pronounced conditional size distortions across imbalance strata. When $K = 30$, UFRT-Reg severely under-rejects in $Q_1$ (0.015--0.017) and over-rejects at more than double the nominal rate in $Q_5$ (0.107--0.109), as $M_n(W)/(n-1)$ averages roughly $30/49 \approx 0.61$ and fluctuates substantially across assignments. Even UFRT-OrcReg and UFRT-Lasso display clear upward conditional slopes, reaching 0.063--0.064 and 0.075--0.083 in $Q_5$, respectively. By contrast, CFRT-RS and CFRT-Orc maintain flat conditional profiles; when $R^2 \approx 0.67$, both are mildly conservative in $Q_1$--$Q_4$ while peaking right at 0.048--0.050 in $Q_5$, eliminating high-imbalance over-rejection.

Under the alternative (Table~\ref{tab:Power_linear}), CFRT-RS closely tracks the oracle benchmark CFRT-Orc---corroborating Corollary~\ref{cor:combined_guarantees}---and delivers uniform power gains over UFRT-DM across all quintiles (for example, 0.48 versus 0.35 overall at $K = 18, R^2 \approx 0.67$). Notably, when $K = 30$ and $R^2 \approx 0.33$, overfitting all 30 covariates in $n = 50$ causes UFRT-Reg power to drop to 0.43 (well below UFRT-DM at 0.62), whereas CFRT-RS achieves 0.67, outperforming both UFRT-DM and UFRT-Lasso (0.60) and nearly matching UFRT-OrcReg (0.69).

\begin{table}[htbp]
\centering
\caption{High-dimensional continuous outcomes ($n=50$): Empirical size ($\tau=0$, $\alpha=0.05$) overall and within Mahalanobis distance quintiles $Q_1$--$Q_5$ across 50,000 replications.}
\label{tab:Size_linear}
\small\setlength{\tabcolsep}{8pt}
\begin{tabular}{@{}lcccccc@{}}
\toprule
Method & Unconditional & \multicolumn{5}{c}{Conditional}\\
\cmidrule(l){3-7}
 &  & $Q_1$ & $Q_2$ & $Q_3$ & $Q_4$ & $Q_5$ \\
\midrule
&\multicolumn{6}{c}{Small $R^2\approx0.33$} \\ \cmidrule(l){2-7}
$K=18$ &&&&&&\\
CFRT-RS     & 0.052 & 0.048 & 0.052 & 0.051 & \textbf{0.054} & \textbf{0.053} \\
CFRT-Orc    & 0.050 & 0.052 & 0.052 & 0.048 & 0.049 & 0.050 \\
UFRT-DM     & 0.051 & 0.035 & 0.043 & 0.051 & \textbf{0.060} & \textbf{0.064} \\
UFRT-Reg    & 0.049 & 0.026 & 0.038 & 0.047 & \textbf{0.054} & \textbf{0.080} \\
UFRT-OrcReg & 0.050 & 0.041 & 0.045 & \textbf{0.054} & 0.051 & \textbf{0.057} \\
UFRT-Lasso  & 0.049 & 0.032 & 0.042 & 0.048 & \textbf{0.055} & \textbf{0.069} \\[0.4em]
$K=30$ &&&&&&\\
CFRT-RS     & 0.052 & 0.046 & 0.049 & 0.051 & 0.052 & \textbf{0.059} \\
CFRT-Orc    & 0.046 & 0.042 & 0.043 & 0.047 & 0.048 & 0.052 \\
UFRT-DM     & 0.049 & 0.039 & 0.044 & 0.051 & 0.051 & \textbf{0.062} \\
UFRT-Reg    & 0.051 & 0.017 & 0.029 & 0.037 & \textbf{0.062} & \textbf{0.109} \\
UFRT-OrcReg & 0.049 & 0.034 & 0.044 & 0.049 & \textbf{0.058} & \textbf{0.063} \\
UFRT-Lasso  & 0.049 & 0.031 & 0.041 & 0.045 & \textbf{0.055} & \textbf{0.075} \\[0.4em]
\midrule
&\multicolumn{6}{c}{Large $R^2\approx0.67$} \\ \cmidrule(l){2-7}
$K=18$ &&&&&&\\
CFRT-RS     & 0.038 & 0.031 & 0.032 & 0.037 & 0.042 & 0.050 \\
CFRT-Orc    & 0.043 & 0.042 & 0.038 & 0.042 & 0.046 & 0.048 \\
UFRT-DM     & 0.049 & 0.024 & 0.037 & 0.048 & \textbf{0.059} & \textbf{0.079} \\
UFRT-Reg    & 0.051 & 0.026 & 0.041 & 0.049 & \textbf{0.059} & \textbf{0.081} \\
UFRT-OrcReg & 0.050 & 0.042 & 0.048 & 0.049 & \textbf{0.053} & \textbf{0.057} \\
UFRT-Lasso  & 0.051 & 0.031 & 0.045 & 0.048 & \textbf{0.058} & \textbf{0.076} \\[0.4em]
$K=30$ &&&&&&\\
CFRT-RS     & 0.034 & 0.022 & 0.030 & 0.032 & 0.038 & 0.048 \\
CFRT-Orc    & 0.037 & 0.029 & 0.033 & 0.035 & 0.039 & 0.050 \\
UFRT-DM     & 0.049 & 0.028 & 0.042 & 0.049 & \textbf{0.056} & \textbf{0.070} \\
UFRT-Reg    & 0.050 & 0.015 & 0.029 & 0.038 & \textbf{0.060} & \textbf{0.107} \\
UFRT-OrcReg & 0.049 & 0.036 & 0.044 & 0.050 & \textbf{0.053} & \textbf{0.064} \\
UFRT-Lasso  & 0.050 & 0.024 & 0.038 & 0.045 & \textbf{0.058} & \textbf{0.083} \\
\bottomrule
\end{tabular}
\end{table}

% \begin{figure}[htbp]
%     \centering
%     \includegraphics[width=0.88\linewidth]{Figure/Figure_simu_conti_size.pdf}
%     \caption{High-dimensional continuous outcomes ($n=50$): Conditional null rejection rates across Mahalanobis quintiles $Q_1$--$Q_5$ at $\alpha=0.05$.}
%     \label{fig:simu_conti_size}
% \end{figure}

\begin{table}[htbp]
\centering
\caption{High-dimensional continuous outcomes ($n=50$): Empirical power ($\tau \in \{0.4, 0.8\}$, $\alpha=0.05$) overall and within Mahalanobis distance quintiles $Q_1$--$Q_5$.}
\label{tab:Power_linear}
\small\setlength{\tabcolsep}{8pt}
\begin{tabular}{@{}lcccccc@{}}
\toprule
Method & Unconditional & \multicolumn{5}{c}{Conditional}\\
\cmidrule(l){3-7}
 &  & $Q_1$ & $Q_2$ & $Q_3$ & $Q_4$ & $Q_5$ \\
\midrule
&\multicolumn{6}{c}{Small $R^2\approx0.33$, $\tau=0.8$} \\ \cmidrule(l){2-7}
$K=18$ &&&&&&\\
CFRT-RS     & 0.66 & 0.68 & 0.67 & 0.66 & 0.65 & 0.64 \\
CFRT-Orc    & 0.67 & 0.68 & 0.68 & 0.67 & 0.66 & 0.65 \\
UFRT-DM     & 0.61 & 0.60 & 0.61 & 0.61 & 0.61 & 0.60 \\
UFRT-Reg    & 0.57 & 0.56 & 0.57 & 0.57 & 0.58 & 0.58 \\
UFRT-OrcReg & 0.72 & 0.72 & 0.73 & 0.72 & 0.72 & 0.73 \\
UFRT-Lasso  & 0.63 & 0.63 & 0.64 & 0.63 & 0.64 & 0.63 \\[0.4em]
$K=30$ &&&&&&\\
CFRT-RS     & 0.67 & 0.69 & 0.67 & 0.67 & 0.65 & 0.65 \\
CFRT-Orc    & 0.67 & 0.69 & 0.67 & 0.67 & 0.66 & 0.65 \\
UFRT-DM     & 0.62 & 0.63 & 0.62 & 0.63 & 0.62 & 0.62 \\
UFRT-Reg    & 0.43 & 0.38 & 0.42 & 0.44 & 0.44 & 0.47 \\
UFRT-OrcReg & 0.69 & 0.70 & 0.69 & 0.69 & 0.68 & 0.68 \\
UFRT-Lasso  & 0.60 & 0.60 & 0.60 & 0.61 & 0.60 & 0.60 \\[0.4em]
\midrule
&\multicolumn{6}{c}{Large $R^2\approx0.67$, $\tau=0.4$} \\ \cmidrule(l){2-7}
$K=18$ &&&&&&\\
CFRT-RS     & 0.48 & 0.51 & 0.49 & 0.48 & 0.46 & 0.45 \\
CFRT-Orc    & 0.55 & 0.57 & 0.55 & 0.55 & 0.53 & 0.52 \\
UFRT-DM     & 0.35 & 0.33 & 0.34 & 0.36 & 0.36 & 0.37 \\
UFRT-Reg    & 0.58 & 0.57 & 0.56 & 0.58 & 0.57 & 0.59 \\
UFRT-OrcReg & 0.72 & 0.72 & 0.72 & 0.73 & 0.72 & 0.72 \\
UFRT-Lasso  & 0.61 & 0.61 & 0.60 & 0.62 & 0.60 & 0.61 \\[0.4em]
$K=30$ &&&&&&\\
CFRT-RS     & 0.42 & 0.44 & 0.43 & 0.42 & 0.41 & 0.40 \\
CFRT-Orc    & 0.51 & 0.53 & 0.52 & 0.50 & 0.51 & 0.50 \\
UFRT-DM     & 0.35 & 0.33 & 0.35 & 0.36 & 0.36 & 0.36 \\
UFRT-Reg    & 0.43 & 0.37 & 0.41 & 0.44 & 0.46 & 0.47 \\
UFRT-OrcReg & 0.69 & 0.69 & 0.69 & 0.68 & 0.68 & 0.69 \\
UFRT-Lasso  & 0.54 & 0.53 & 0.53 & 0.54 & 0.55 & 0.55 \\
\bottomrule
\end{tabular}
\end{table}

\paragraph{Discrete-outcome results.}
Tables~\ref{tab:discrete_size} and~\ref{tab:discrete_power} summarize the discrete-outcome simulations. Because $n_1 = n_0 = 25$ restricts the difference-in-means statistic on discrete outcomes to at most 51 distinct support values, all DM-based procedures are naturally conservative under $H_0$ ($\approx 0.018$--$0.034$), reflecting the finite-sample discreteness bound $m_{n,j}$ in Theorem~\ref{thm:finite_validity}. Continuous tie-breaking through regression adjustment brings the unconditional size of UFRT-Reg and UFRT-Lasso to 0.050, but once again induces substantial conditional over-rejection in $Q_5$ (up to 0.104 for UFRT-Reg and 0.069 for UFRT-Lasso). Despite operating with a conservative discrete test statistic, CFRT-RS achieves higher power than UFRT-DM, UFRT-Reg, and UFRT-Lasso across all four discrete designs (for example, 0.81 versus 0.79 for UFRT-Lasso, 0.76 for UFRT-DM, and 0.56 for UFRT-Reg when $K = 30, R^2 \approx 0.67$).

\begin{table}[htbp]
\centering
\caption{High-dimensional discrete outcomes ($n=50$): Empirical size ($\tau=0$, $\alpha=0.05$) overall and within Mahalanobis distance quintiles $Q_1$--$Q_5$.}
\label{tab:discrete_size}
\small\setlength{\tabcolsep}{8pt}
\begin{tabular}{@{}lcccccc@{}}
\toprule
Method & Unconditional & \multicolumn{5}{c}{Conditional}\\
\cmidrule(l){3-7}
 &  & $Q_1$ & $Q_2$ & $Q_3$ & $Q_4$ & $Q_5$ \\
\midrule
&\multicolumn{6}{c}{Small $R^2\approx0.33$} \\ \cmidrule(l){2-7}
$K=18$ &&&&&&\\
CFRT-RS     & 0.028 & 0.024 & 0.028 & 0.024 & 0.032 & 0.034 \\
CFRT-Orc    & 0.024 & 0.022 & 0.025 & 0.021 & 0.026 & 0.026 \\
UFRT-DM     & 0.029 & 0.023 & 0.028 & 0.023 & 0.033 & 0.036 \\
UFRT-Reg    & 0.050 & 0.030 & 0.037 & 0.044 & \textbf{0.057} & \textbf{0.083} \\
UFRT-OrcReg & 0.050 & 0.041 & 0.050 & 0.048 & \textbf{0.057} & \textbf{0.057} \\
UFRT-Lasso  & 0.050 & 0.037 & 0.044 & 0.045 & \textbf{0.057} & \textbf{0.069} \\[0.4em]
$K=30$ &&&&&&\\
CFRT-RS     & 0.027 & 0.025 & 0.026 & 0.026 & 0.027 & 0.031 \\
CFRT-Orc    & 0.022 & 0.022 & 0.021 & 0.022 & 0.022 & 0.023 \\
UFRT-DM     & 0.026 & 0.021 & 0.023 & 0.026 & 0.029 & 0.031 \\
UFRT-Reg    & 0.049 & 0.017 & 0.028 & 0.043 & \textbf{0.057} & \textbf{0.101} \\
UFRT-OrcReg & 0.051 & 0.044 & 0.045 & 0.049 & \textbf{0.055} & \textbf{0.061} \\
UFRT-Lasso  & 0.051 & 0.042 & 0.043 & 0.045 & \textbf{0.059} & \textbf{0.065} \\[0.4em]
\midrule
&\multicolumn{6}{c}{Large $R^2\approx0.67$} \\ \cmidrule(l){2-7}
$K=18$ &&&&&&\\
CFRT-RS     & 0.024 & 0.023 & 0.022 & 0.023 & 0.027 & 0.025 \\
CFRT-Orc    & 0.021 & 0.022 & 0.021 & 0.021 & 0.021 & 0.021 \\
UFRT-DM     & 0.028 & 0.017 & 0.023 & 0.028 & 0.032 & 0.038 \\
UFRT-Reg    & 0.050 & 0.027 & 0.035 & 0.051 & \textbf{0.054} & \textbf{0.081} \\
UFRT-OrcReg & 0.050 & 0.043 & 0.048 & 0.052 & 0.052 & \textbf{0.057} \\
UFRT-Lasso  & 0.050 & 0.033 & 0.042 & \textbf{0.053} & \textbf{0.055} & \textbf{0.068} \\[0.4em]
$K=30$ &&&&&&\\
CFRT-RS     & 0.023 & 0.020 & 0.023 & 0.021 & 0.025 & 0.024 \\
CFRT-Orc    & 0.018 & 0.017 & 0.019 & 0.018 & 0.016 & 0.018 \\
UFRT-DM     & 0.029 & 0.021 & 0.024 & 0.032 & 0.033 & 0.034 \\
UFRT-Reg    & 0.049 & 0.014 & 0.028 & 0.039 & \textbf{0.062} & \textbf{0.104} \\
UFRT-OrcReg & 0.050 & 0.045 & 0.046 & 0.049 & 0.052 & \textbf{0.060} \\
UFRT-Lasso  & 0.050 & 0.035 & 0.041 & 0.051 & \textbf{0.055} & \textbf{0.069} \\
\bottomrule
\end{tabular}
\end{table}

% \begin{figure}[htbp]
%     \centering
%     \includegraphics[width=0.88\linewidth]{Figure/Figure_simu_discrete_size.pdf}
%     \caption{High-dimensional discrete outcomes ($n=50$): Conditional null rejection rates across Mahalanobis quintiles $Q_1$--$Q_5$ at $\alpha=0.05$.}
%     \label{fig:simu_discrete_size}
% \end{figure}

\begin{table}[htbp]
\centering
\caption{High-dimensional discrete outcomes ($n=50$): Empirical power ($\tau=0.4$ added after thresholding, $\alpha=0.05$) overall and within Mahalanobis distance quintiles $Q_1$--$Q_5$.}
\label{tab:discrete_power}
\small\setlength{\tabcolsep}{8pt}
\begin{tabular}{@{}lcccccc@{}}
\toprule
Method & Unconditional & \multicolumn{5}{c}{Conditional}\\
\cmidrule(l){3-7}
 &  & $Q_1$ & $Q_2$ & $Q_3$ & $Q_4$ & $Q_5$ \\
\midrule
&\multicolumn{6}{c}{Small $R^2\approx0.33$, $\tau=0.4$} \\ \cmidrule(l){2-7}
$K=18$ &&&&&&\\
CFRT-RS     & 0.77 & 0.80 & 0.78 & 0.77 & 0.77 & 0.75 \\
CFRT-Orc    & 0.77 & 0.79 & 0.78 & 0.77 & 0.77 & 0.76 \\
UFRT-DM     & 0.77 & 0.78 & 0.77 & 0.76 & 0.76 & 0.76 \\
UFRT-Reg    & 0.64 & 0.65 & 0.65 & 0.64 & 0.64 & 0.64 \\
UFRT-OrcReg & 0.80 & 0.81 & 0.80 & 0.79 & 0.80 & 0.79 \\
UFRT-Lasso  & 0.73 & 0.74 & 0.73 & 0.72 & 0.72 & 0.72 \\[0.4em]
$K=30$ &&&&&&\\
CFRT-RS     & 0.79 & 0.80 & 0.79 & 0.79 & 0.79 & 0.77 \\
CFRT-Orc    & 0.78 & 0.79 & 0.79 & 0.79 & 0.78 & 0.77 \\
UFRT-DM     & 0.76 & 0.76 & 0.76 & 0.76 & 0.76 & 0.75 \\
UFRT-Reg    & 0.43 & 0.37 & 0.41 & 0.43 & 0.45 & 0.47 \\
UFRT-OrcReg & 0.77 & 0.77 & 0.78 & 0.77 & 0.78 & 0.77 \\
UFRT-Lasso  & 0.71 & 0.71 & 0.71 & 0.72 & 0.72 & 0.70 \\[0.4em]
\midrule
&\multicolumn{6}{c}{Large $R^2\approx0.67$, $\tau=0.4$} \\ \cmidrule(l){2-7}
$K=18$ &&&&&&\\
CFRT-RS     & 0.82 & 0.85 & 0.83 & 0.82 & 0.81 & 0.78 \\
CFRT-Orc    & 0.82 & 0.85 & 0.83 & 0.82 & 0.81 & 0.79 \\
UFRT-DM     & 0.76 & 0.79 & 0.76 & 0.76 & 0.75 & 0.73 \\
UFRT-Reg    & 0.77 & 0.79 & 0.78 & 0.77 & 0.77 & 0.76 \\
UFRT-OrcReg & 0.91 & 0.91 & 0.90 & 0.90 & 0.91 & 0.90 \\
UFRT-Lasso  & 0.83 & 0.85 & 0.84 & 0.83 & 0.83 & 0.82 \\[0.4em]
$K=30$ &&&&&&\\
CFRT-RS     & 0.81 & 0.84 & 0.83 & 0.81 & 0.81 & 0.79 \\
CFRT-Orc    & 0.84 & 0.85 & 0.85 & 0.84 & 0.84 & 0.82 \\
UFRT-DM     & 0.76 & 0.77 & 0.76 & 0.76 & 0.76 & 0.74 \\
UFRT-Reg    & 0.56 & 0.51 & 0.55 & 0.57 & 0.57 & 0.58 \\
UFRT-OrcReg & 0.92 & 0.92 & 0.92 & 0.92 & 0.91 & 0.91 \\
UFRT-Lasso  & 0.79 & 0.79 & 0.79 & 0.79 & 0.78 & 0.77 \\
\bottomrule
\end{tabular}
\end{table}

\paragraph{Single-pass conditioning versus repeated statistic refitting.}
Contrasting CFRT-RS with UFRT-Lasso illuminates how covariate screening interacts with randomization inference. Because UFRT-Lasso embeds variable selection inside the test statistic, it must refit CV-Lasso $R$ times per $p$-value to preserve exchangeability under $H_0$; while this guarantees finite-sample unconditional validity without sparsity assumptions, it leaves conditional Type~I error inflated in high-imbalance realizations and multiplies Lasso computation by $R$. Conversely, CFRT-RS executes CV-Lasso only once on the observed data to define the conditioning support $\widehat{S}_n$, relying on uniform support recovery (Theorem~\ref{thm:uniform_lasso}) for exact oracle coupling. Even in finite-sample settings where cross-validation mildly over-selects a few noise variables ($S^\circ \subset \widehat{S}_n$), all genuinely prognostic directions remain balanced inside the reference ball; the slightly higher neighborhood dimension merely induces mild conservatism in $Q_1$--$Q_4$ (as seen in Table~\ref{tab:Size_linear} at $R^2 \approx 0.67$, where CFRT-RS overall size is 0.034 versus 0.037 for CFRT-Orc) rather than conditional over-rejection.

\section{Empirical Application: Resuscitation Simulation Training}
\label{sec:application}

We illustrate our methodology using data from the parallel-group randomized controlled trial reported in \citet{Low_etal_2024}, conducted in 2022 at the Emergency Medicine Department of the National University Hospital, Singapore (publicly available via Harvard Dataverse, DOI: \texttt{10.7910/DVN/KHAYXN}). Forty junior doctors were randomized to either Virtual Patient Simulation (VPS, $n_1 = 19$, individual training on personal devices via the \textit{Full Code} platform) or In-Person Simulation (IPS, $n_0 = 21$, small-team high-fidelity mannequin training) for novice resuscitation training. Two blinded raters independently scored each participant's subsequent assessment performance using structured checklists across two primary clinical scenarios---\textit{Sepsis} and \textit{Trauma}---alongside a secondary outcome measuring learner satisfaction on the 5-item Student Satisfaction with Learning Scale (\textit{SSLS}).

Table~\ref{tab:descripive_low} summarizes baseline covariates
and outcomes by treatment arm, revealing notable imbalances
in sex (84\% versus 62\% men) and time elapsed between
training and assessment (33.74 versus 48.60 days).
Table~\ref{tab:effectCI_low} reproduces the standard
Neyman--Pearson estimates reported by \citet{Low_etal_2024},
showing no statistically significant differences in
Sepsis or Trauma checklist scores, but significantly
lower learner satisfaction in the VPS arm.

\begin{table}[htbp]
\centering
\caption{Baseline characteristics and outcomes by treatment arm \citep{Low_etal_2024}.}
\label{tab:descripive_low}
\small\setlength{\tabcolsep}{10pt}
\begin{tabular}{@{}lrrrr@{}}
\toprule
& \multicolumn{2}{c}{\textbf{IPS ($n_0=21$)}} & \multicolumn{2}{c}{\textbf{VPS ($n_1=19$)}} \\
\cmidrule(lr){2-3}\cmidrule(l){4-5}
Variable & Mean & SD & Mean & SD \\
\midrule
\multicolumn{5}{@{}l}{\textit{Pre-treatment covariates}} \\
Age (years) & 27.10 & 2.02 & 27.21 & 2.46 \\
Men (indicator) & 0.62 & 0.50 & 0.84 & 0.37 \\
Years post-graduation & 3.24 & 1.22 & 2.74 & 0.99 \\
Prior emergency department experience (months) & 5.19 & 6.47 & 6.37 & 9.67 \\
Time from training to assessment (\textit{duration}, days) & 48.60 & 28.02 & 33.74 & 22.30 \\
\midrule
\multicolumn{5}{@{}l}{\textit{Outcomes}} \\
Sepsis checklist score & 36.02 & 6.07 & 38.03 & 4.36 \\
Trauma checklist score & 37.17 & 4.22 & 36.24 & 5.69 \\
Learner satisfaction (SSLS) & 22.90 & 1.70 & 19.95 & 2.90 \\
\bottomrule
\end{tabular}
\end{table}

\begin{table}[htbp]
\centering
\caption{Neyman--Pearson point estimates and 95\% confidence intervals reported in \citet{Low_etal_2024}.}
\label{tab:effectCI_low}
\small
\begin{tabular}{@{}lcc@{}}
\toprule
\textbf{Outcome} & \textbf{Unadjusted mean difference (VPS $-$ IPS)} & \textbf{Adjusted mean difference} \\
\midrule
Sepsis scenario & $2.0$ ($95\%$ CI: $[-1.4, 5.4]$) & $2.5$ ($95\%$ CI: $[-1.0, 6.0]$) \\
Trauma scenario & $-0.9$ ($95\%$ CI: $[-4.2, 2.3]$) & $-1.4$ ($95\%$ CI: $[-4.7, 1.8]$) \\
SSLS            & $-3.0$ ($95\%$ CI: $[-5.0, -1.0]$) & --- \\
\bottomrule
\end{tabular}
\end{table}

Treating IPS as control and VPS as treatment, we standardize all pre-treatment covariates on the pooled sample and impute the single missing value in \textit{duration} at the pooled mean alongside a missingness indicator, yielding $K = 6$ baseline covariates. Full-sample $R^2$ values from regressing outcomes on these six covariates are 0.28 (Sepsis), 0.31 (Trauma), and 0.04 (SSLS)---placing both primary clinical outcomes above our theoretical local-efficiency threshold ($0.26$) in Theorem~\ref{thm:power_gain}. We compare UFRT-DM, UFRT-Reg, UFRT-Lasso, CFRT-RS (using CV-Lasso selected covariates), and CFRT-All (conditioning on all six covariates), using $R = 10,000$ accepted assignments at target acceptance probability $\rho = 0.001$ and inverting constant-effect sharp-null tests $H_{0,\tau_0}: Y_i(1) - Y_i(0) = \tau_0$ to form 95\% confidence intervals.

In Step~1 of CFRT-RS, CV-Lasso selected four covariates
for Sepsis (years post-graduation, prior ED experience,
duration, and the missingness indicator; reduced $R^2=0.27$),
five for Trauma (the same four covariates plus sex;
reduced $R^2=0.28$), and four for SSLS (age, sex,
duration, and the missingness indicator; reduced $R^2=0.03$).

\begin{table}[htbp]
\centering
\caption{95\% randomization confidence intervals (VPS $-$ IPS) and interval lengths.}
\label{tab:effectCI}
\small\setlength{\tabcolsep}{9pt}
\begin{tabular}{@{}lcccccc@{}}
\toprule
\textbf{Method} & \multicolumn{2}{c}{\textbf{Sepsis}} & \multicolumn{2}{c}{\textbf{Trauma}} & \multicolumn{2}{c}{\textbf{SSLS}} \\
\cmidrule(lr){2-3}\cmidrule(lr){4-5}\cmidrule(l){6-7}
 & 95\% CI & Length & 95\% CI & Length & 95\% CI & Length \\
\midrule
UFRT-DM  & $[-1.4, 5.5]$ & 6.9 & $[-4.1, 2.3]$ & 6.4 & $[-4.5, -1.5]$ & 3.0 \\
UFRT-Reg & $[0.3, 6.9]$  & 6.6 & $[-3.9, 2.4]$ & 6.3 & $[-5.4, -2.0]$ & 3.4 \\
UFRT-Lasso & $[0.2, 6.8]$  & 6.6 & $[-4.3, 2.2 ]$ & 6.5 & $[-4.6,-1.4]$ & 3.2 \\
CFRT-RS  & $[-0.9, 5.9]$ & 6.8 & $[-4.1, 2.0]$ & 6.1 & $[-4.5, -1.5]$ & 3.0 \\
CFRT-All & $[-1.0, 6.3]$ & 7.3 & $[-3.9, 2.2]$ & 6.1 & $[-4.8, -1.6]$ & 3.2 \\
\bottomrule
\end{tabular}
\end{table}

\begin{table}[htbp]
\centering
\caption{Plug-in estimates of conditional neighborhood size distortion ($\widehat{g}_{\rho, 0.05}(b^{\mathrm{obs}}) - 0.05$) for CFRT-RS.}
\label{tab:size_est_realdata}
\small\setlength{\tabcolsep}{14pt}
\begin{tabular}{@{}lccc@{}}
\toprule
Diagnostic & \textbf{Sepsis} & \textbf{Trauma} & \textbf{SSLS} \\
\midrule
Estimated neighborhood size distortion & $+0.006$ & $-0.007$ & $+0.004$ \\
\bottomrule
\end{tabular}
\end{table}

Table~\ref{tab:effectCI} presents the resulting 95\% randomization confidence intervals. UFRT-DM closely matches the unadjusted Neyman--Pearson intervals in Table~\ref{tab:effectCI_low}, with a slightly tighter interval on SSLS (3.0 versus 4.0). By contrast, UFRT-Reg shifts the Sepsis interval upward to $[0.3, 6.9]$---suggesting a statistically significant benefit of VPS that is highly sensitive to which subset of covariates enters the small-sample regression---and widens the SSLS interval from 3.0 to 3.4 where covariates have virtually no explanatory power ($R^2 = 0.03$). Both CFRT procedures produce stable substantive conclusions aligned with \citet{Low_etal_2024}: neither primary resuscitation score (Sepsis or Trauma) rejects the null hypothesis of zero effect, whereas learner satisfaction (SSLS) is significantly lower under VPS ($[-4.5, -1.5]$). Screening out uninformative covariates in CFRT-RS reduces the Sepsis confidence interval length from 7.3 (CFRT-All) to 6.8, achieves the shortest interval on Trauma (6.1), and matches the 3.0 length on SSLS. Finally, Table~\ref{tab:size_est_realdata} reports the sample plug-in diagnostic of Appendix~\ref{app:numerical_size} evaluated conditional on each selected support $\widehat{S}_n$ (capturing the neighborhood-radius distortion component in Proposition~\ref{prop:distortion_bounds}, while selection uncertainty is governed asymptotically by Theorem~\ref{thm:uniform_lasso}); across all three outcomes, the estimated conditional size distortion at $\rho = 0.001$ lies within $\pm 0.007$ of the nominal 0.05 level.

\section{Conclusion}
\label{sec:conclusion}
Small-sample randomized experiments remain indispensable across clinical medicine and the social sciences, yet realized covariate imbalances can substantially distort the conditional Type~I error rate and erode the power of 
standard randomization tests. This paper develops a scalable and theoretically grounded Conditional Fisher 
Randomization Test (CFRT) tailored to continuous and high-dimensional baseline covariates. 
By defining the reference set as an observed-centered adjusted Mahalanobis ball calibrated via noncentral chi-square 
quantiles, our approach eliminates the exponential $2^{-K}$ sign-matching bottleneck of existing continuous-covariate 
CFRTs while admitting transparent finite-population asymptotic analysis.

Formulating conditional validity across positive-probability
covariate-imbalance strata enables us to characterize the
asymptotic conditional rejection probabilities within these
strata, derive explicit non-asymptotic bounds on neighborhood
distortion, and prove local-alternative power improvements
over unconditional difference-in-means tests whenever baseline
covariates explain a moderate share of outcome variation
($R^2 > 0.2595$ at $\alpha = 0.05$). Incorporating Lasso extends these finite-population guarantees  to growing candidate dimensions through an exact support-recovery coupling that remains invariant to homogeneous 
treatment effects. 

Monte Carlo simulations and an application to a randomized
clinical training experiment demonstrate that these
theoretical results have important practical implications.
In experiments with only 50 participants, unconditional
randomization tests exhibit substantial conditional size
distortions despite maintaining approximately correct
overall size. In particular, regression-adjusted FRTs
can reject at more than twice the nominal significance
level among assignments with substantial covariate
imbalance. The proposed CFRT substantially reduces these
distortions while delivering meaningful power gains over
several unconditional alternatives. These benefits are
particularly pronounced when the number of candidate
covariates is large relative to the experimental sample
size.

The empirical application further illustrates that the
advantages of CFRT extend beyond efficiency. CFRT yields
shorter confidence intervals for two of the three outcomes,
while conventional regression adjustment produces a shorter
interval for the third. However, for this outcome, regression
adjustment also changes the treatment-effect estimate and
the resulting statistical conclusion. This illustrates
how inference based on regression adjustment can be
sensitive to the choice of covariates, affecting not only
precision but also the estimated treatment effect.
By conditioning on covariate imbalance without modifying
the treatment-effect estimator through regression adjustment,
CFRT offers a more robust basis for inference in small
randomized experiments.

\bibliographystyle{apalike}
\bibliography{ref}

\newpage
\appendix

\section{Proofs for Grouped Calibration, Distortion, and Local Power}
\label{app:core_proofs}

Throughout this appendix, $\mathbb{P}_n$ denotes complete randomization with the finite population held fixed, and $\mathbb{P}_G$ (with expectation $\mathbb{E}_G$) denotes the joint Gaussian law of $(T_0, B)$ in Assumption~\ref{ass:joint_gaussian}. The covariate dimension $d$ is fixed, $\sigma > 0$, and $\rho \in (0,1)$ is fixed unless $\rho_n$ is explicitly indicated. Under $H_0$, write $T_n = T_{n,0}$ and $V_n = |T_{n,0}|$, and abbreviate $E_{\rho,b} = E_{\rho,b}^G$.

\subsection{Finite-Sample Validity and Reference-Error Bounds}

\begin{lemma}[Inclusive-tail calibration]
\label{lem:inclusive_tail}
Let $V$ be a random variable with finite support, $D(t) = \mathbb{P}(V \ge t)$, and $p = D(V)$. If $m = \sup_t \mathbb{P}(V = t)$, then for every $u \in [0,1]$,
\[
\max\{0, u - m\} \le \mathbb{P}(p \le u) \le u.
\]
\end{lemma}

\begin{proof}
Order the distinct attainable values of $V$ as $v_1 < \dots < v_L$ with positive point masses $w_\ell = \mathbb{P}(V = v_\ell) > 0$, and set $a_\ell = \sum_{k=\ell}^L w_k$. The attainable values of $p = D(V)$ are $a_1 = 1 > a_2 > \dots > a_L > 0$. For any $u \in [0,1]$, $\mathbb{P}(p \le u)$ equals the largest $a_\ell$ not exceeding $u$ (or $0$ if $u < a_L$), which is at most $u$. Since consecutive elements of $\{0, a_L, \dots, a_1 = 1\}$ differ by a single point mass $w_\ell \le m$, the gap $u - \mathbb{P}(p \le u)$ cannot exceed $m$.
\end{proof}

\begin{proof}[Proof of Theorem~\ref{thm:finite_validity} and Proposition~\ref{prop:finite_error_bound}]
Condition on any nonempty stratum $A_{n,j}$. Under $H_0$, $V_n(W)$ has conditional upper-tail function $D_{n,j}$ on $A_{n,j}$, and $p_n^J(W) = D_{n,j}\{V_n(W)\}$. Lemma~\ref{lem:inclusive_tail} immediately yields
\[
0 \le \alpha - \mathbb{P}_{n,0}(p_n^J(W) \le \alpha \mid W \in A_{n,j}) \le m_{n,j}.
\]
Averaging with weights $\pi_{n,j}$ gives $\mathbb{P}_{n,0}(p_n^J(W) \le \alpha) \le \alpha$. Applying the same argument on each nonempty exact fiber $\{\Delta_n(W) = \delta\}$ gives $\mathbb{P}_{n,0}(p_n^{\mathrm{ex}}(W) \le \alpha \mid \Delta_n(W) = \delta) \le \alpha$; since $J_n(W) = j_n\{\Delta_n(W)\}$ is measurable with respect to $\Delta_n(W)$, the law of iterated expectations yields $\mathbb{P}_{n,0}(p_n^{\mathrm{ex}}(W) \le \alpha \mid W \in A_{n,j}) \le \alpha$.

For Proposition~\ref{prop:finite_error_bound}, on the event $\{e_{n,j}(W) \le u\}$ we have $|p_n^A(W) - p_n^J(W)| \le u$ for $W \in A_{n,j}$. Therefore,
\begin{align*}
\mathbb{P}_{n,0}(p_n^A(W) \le \alpha \mid W \in A_{n,j}) &\le \mathbb{P}_{n,0}(p_n^J(W) \le \alpha + u \mid W \in A_{n,j}) + b_{n,j}(u), \\
\mathbb{P}_{n,0}(p_n^A(W) \le \alpha \mid W \in A_{n,j}) &\ge \mathbb{P}_{n,0}(p_n^J(W) \le \alpha - u \mid W \in A_{n,j}) - b_{n,j}(u).
\end{align*}
Applying Lemma~\ref{lem:inclusive_tail} (clipping thresholds to $[0,1]$) establishes $s_{n,j}^A(\alpha) \le \alpha + u + b_{n,j}(u)$ and $|s_{n,j}^A(\alpha) - \alpha| \le u + b_{n,j}(u) + m_{n,j}$. Averaging over $j$ gives the overall bound.
\end{proof}

\subsection{Uniform Approximation of Moving Reference Tails and Grouped Limits}

For $b \in \mathbb{R}^d$ and $t \ge 0$, define the convex sets in $\mathbb{R}^{d+1}$:
\[
\mathcal{B}_b = \bigl\{ (a, x) \in \mathbb{R} \times \mathbb{R}^d : \|x - b\| \le r_\rho(b) \bigr\}, \qquad
\mathcal{S}_{b,t} = \bigl\{ (a, x) \in \mathbb{R} \times \mathbb{R}^d : |a| < t,\; \|x - b\| \le r_\rho(b) \bigr\}.
\]
Let $q_n(b) = \mathbb{P}_{n,0}\{(T_n, B_n) \in \mathcal{B}_b\}$, $a_n(b,t) = \mathbb{P}_{n,0}\{(T_n, B_n) \in \mathcal{S}_{b,t}\}$, and $a_G(b,t) = \mathbb{P}_G\{(T_0, B) \in \mathcal{S}_{b,t}\}$. Because $\mathbb{P}_G\{(T_0, B) \in \mathcal{B}_b\} = \rho$ by definition of $r_\rho(b)$, equation~\eqref{eq:dn_convex} implies $|q_n(b) - \rho| \le \psi_n$ and $|a_n(b,t) - a_G(b,t)| \le \psi_n$. Whenever $\psi_n < \rho$, $q_n(b) \ge \rho - \psi_n > 0$. Writing $H_{n,b}(t) = 1 - a_n(b,t)/q_n(b)$ and $H_{\rho,b}(t) = 1 - a_G(b,t)/\rho$, the identity
\[
\frac{a_n(b,t)}{q_n(b)} - \frac{a_G(b,t)}{\rho} = \frac{a_n(b,t) - a_G(b,t)}{\rho} + \frac{a_n(b,t)}{q_n(b)} \frac{\rho - q_n(b)}{\rho},
\]
together with $0 \le a_n(b,t)/q_n(b) \le 1$, yields
\begin{equation}\label{eq:app_uniform_H}
\sup_{b \in \mathbb{R}^d,\, t \ge 0} |H_{n,b}(t) - H_{\rho,b}(t)| \le \frac{2 \psi_n}{\rho}.
\end{equation}

\begin{proof}[Proof of Theorem~\ref{thm:gaussian_size}]
The map $(b, r) \mapsto \mathbb{P}_G(\|B - b\| \le r)$ is continuous and strictly increasing in $r > 0$, making the $\rho$-quantile radius $r_\rho(b)$ continuous in $b$. Because Gaussian spheres have Lebesgue measure zero, dominated convergence implies that $(b, t) \mapsto H_{\rho,b}(t)$ is continuous on $\mathbb{R}^d \times [0, \infty)$. Conditional on $B' = u$, $T_0' \sim \mathcal{N}(\theta^\top u, \sigma^2)$, whose density is strictly positive and bounded by $(\sigma\sqrt{2\pi})^{-1}$; hence the folded variable $|T_0'|$ conditional on $E_{\rho,b}$ has a strictly positive density bounded above by
\begin{equation}\label{eq:app_folded_density}
L_\sigma = \frac{2}{\sigma\sqrt{2\pi}}.
\end{equation}
Thus $H_{\rho,b}(t)$ decreases strictly from $1$ to $0$, $q_{\rho,\alpha}(b) = H_{\rho,b}^{-1}(\alpha)$ is continuous in $b$, and $\mathfrak{p}_\rho(t, b) = H_{\rho,b}(|t|)$ is continuous on $\mathbb{R}^{d+1}$. Moreover, conditional on $B = b$, $|T_0|$ is continuously distributed, so $\mathbb{P}_G\{\mathfrak{p}_\rho(T_0, B) = u\} = 0$ for every $u \in [0,1]$.

By~\eqref{eq:app_uniform_H}, $|p_n^A(W) - \mathfrak{p}_\rho(T_n(W), B_n(W))| \le 2\psi_n/\rho \to 0$. Assumption~\ref{ass:joint_gaussian} and the continuous mapping theorem give $\bigl(p_n^A(W), B_n(W)\bigr) \Rightarrow \bigl(\mathfrak{p}_\rho(T_0, B), B\bigr)$. Since the boundary of $\{(p, b) : p \le \alpha,\, b \in C_j\}$ is contained in $\{p = \alpha\} \cup \{b \in \partial C_j\}$, which has $\mathbb{P}_G$-probability zero, and $\mathbb{P}_n(A_{n,j}) \to \pi_j > 0$ (including when $A_{n,j}$ differs from $\{B_n(W) \in C_j\}$ by $o_{\mathbb{P}_n}(1)$), we obtain
\[
\mathbb{P}_{n,0}(p_n^A(W) \le \alpha \mid W \in A_{n,j}) \longrightarrow \mathbb{P}_G\{\mathfrak{p}_\rho(T_0, B) \le \alpha \mid B \in C_j\} = \mathbb{E}_G\bigl[ D_B\{q_{\rho,\alpha}(B)\} \,\big|\, B \in C_j \bigr].
\]
Summing over strata (or taking $C_j = \mathbb{R}^d$) proves~\eqref{eq:limit_overall_size}. Analogously, the UFRT reference tail converges uniformly to $U(t)$ and the partition-CFRT tail on $A_{n,j}$ converges uniformly to $D_j(t)$, both strictly decreasing and continuous, yielding $D_j\{U^{-1}(\alpha)\}$ and $D_j\{D_j^{-1}(\alpha)\} = \alpha$.
\end{proof}

\subsection{Neighborhood Distortion and Non-Asymptotic Size Decomposition}

\begin{proof}[Proof of Proposition~\ref{prop:distortion_bounds} and Proposition~\ref{prop:quantitative_decomp}]
Since $H_{\rho,b}\{q_{\rho,\alpha}(b)\} = \alpha$ and $H_{\rho,b}(t) = \mathbb{E}_G\{D_{B'}(t) \mid E_{\rho,b}\}$, subtracting $\alpha$ from $g_{\rho,\alpha}(b) = D_b\{q_{\rho,\alpha}(b)\}$ immediately gives~\eqref{eq:distortion_identity}. Two normal distributions $\mathcal{N}(m_1, \sigma^2)$ and $\mathcal{N}(m_2, \sigma^2)$ have densities crossing at $(m_1 + m_2)/2$, so their total-variation distance equals
\[
d_{\mathrm{TV}}\bigl(\mathcal{N}(m_1, \sigma^2),\, \mathcal{N}(m_2, \sigma^2)\bigr) = 2\Phi\!\left(\frac{|m_1 - m_2|}{2\sigma}\right) - 1 \le \frac{|m_1 - m_2|}{\sigma\sqrt{2\pi}}.
\]
Applying this bound to the symmetric event $\{|T| \ge t\}$ with means $m_1 = \theta^\top b$ and $m_2 = \theta^\top B'$ and averaging over $B'$ conditional on $E_{\rho,b}$ (where $|\theta^\top(B' - b)| \le \|\theta\|\, r_\rho(b)$) gives
\[
|g_{\rho,\alpha}(b) - \alpha| \le \sup_{t \ge 0} |H_{\rho,b}(t) - D_b(t)| \le \omega_\rho(b) \le \min\left\{ 1,\; \frac{\|\theta\|\, r_\rho(b)}{\sigma\sqrt{2\pi}} \right\}.
\]
Taking conditional expectations over $B \in C_j$ and unconditional expectations yields $|S_{\rho,j}(\alpha) - \alpha| \le \Omega_{\rho,j}$ and $|S_\rho(\alpha) - \alpha| \le \Omega_\rho$. As $\rho \downarrow 0$, $r_\rho(b) \downarrow 0$ for each fixed $b$, so $\omega_\rho(b) \downarrow 0$ and bounded convergence gives $\Omega_{\rho,j} \to 0$ and $\Omega_\rho \to 0$.

For Proposition~\ref{prop:quantitative_decomp}, write $F_{\rho,n,j}(u) = \mathbb{P}_{n,0}\{\mathfrak{p}_\rho(T_n, B_n) \le u \mid A_{n,j}\}$ and $F_{\rho,G,j}(u) = \mathbb{P}_G\{\mathfrak{p}_\rho(T_0, B) \le u \mid B \in C_j\}$. Weak convergence of the conditional law of $\mathfrak{p}_\rho(T_n, B_n)$ to the continuous CDF $F_{\rho,G,j}$ implies $\varepsilon_{n,j} = \sup_{u \in [0,1]} |F_{\rho,n,j}(u) - F_{\rho,G,j}(u)| \to 0$ by P\'olya's theorem. Note that $|F_{\rho,G,j}(u) - u| = |S_{\rho,j}(u) - u| \le \Omega_{\rho,j}$ for all $u \in (0,1)$. Setting $\delta_n = 2\psi_n/\rho$, equation~\eqref{eq:app_uniform_H} sandwiches $\{p_n^A(W) \le \alpha\}$ between $\{\mathfrak{p}_\rho(T_n, B_n) \le \alpha - \delta_n\}$ and $\{\mathfrak{p}_\rho(T_n, B_n) \le \alpha + \delta_n\}$, so clipping thresholds to $[0,1]$ gives $|s_{n,j}^A(\alpha) - \alpha| \le \delta_n + \varepsilon_{n,j} + \Omega_{\rho,j}$. The unconditional bound follows identically.
\end{proof}

\subsection{Frozen-Outcome Reference Law and Local-Alternative Power}

Under $Y_i(1) = Y_i(0) + \tau_n$ with $\tau_n = \kappa / \sqrt{n}$, we have $T_n^{\mathrm{obs}}(W) = T_{n,0}(W) + \kappa$. For any fixed observed assignment $w^{\mathrm{obs}} \in \mathcal{W}_n$, the frozen outcome vector is $y^{\mathrm{obs}} = Y(0) + (\kappa/\sqrt{n}) w^{\mathrm{obs}}$, so for any candidate draw $W'$,
\[
T_n(W'; y^{\mathrm{obs}}) - T_{n,0}(W') = \kappa\,\mathrm{DM}_n(W', w^{\mathrm{obs}}).
\]
Because $w^{\mathrm{obs}} \in \{0,1\}^n$ has finite-population variance $n e_n(1 - e_n)/(n - 1)$, complete randomization yields the exact moments $\mathbb{E}_n\{\mathrm{DM}_n(W', w^{\mathrm{obs}})\} = 0$ and $\mathrm{Var}_n\{\mathrm{DM}_n(W', w^{\mathrm{obs}})\} = (n - 1)^{-1}$. Since $\mathbb{P}_n(W' \in \mathcal{W}_{n,\rho_n,b}) \ge \rho_n - \psi_n > 0$ whenever $\psi_n < \rho_n$, Chebyshev's inequality gives, uniformly over $b \in \mathbb{R}^d$ and $w^{\mathrm{obs}} \in \mathcal{W}_n$,
\begin{equation}\label{eq:app_frozen_chebyshev}
\mathbb{P}_n\bigl( |T_n(W'; y^{\mathrm{obs}}) - T_{n,0}(W')| > t \,\big|\, W' \in \mathcal{W}_{n,\rho_n,b} \bigr) \le \frac{\kappa^2}{(n - 1)(\rho_n - \psi_n) t^2}, \qquad t > 0.
\end{equation}
Let $\widetilde{H}_{n,b,w^{\mathrm{obs}}}(u) = \mathbb{P}_n\{|T_n(W'; y^{\mathrm{obs}})| \ge u \mid W' \in \mathcal{W}_{n,\rho_n,b}\}$ denote the frozen-outcome reference tail. Using $\bigl||x + h| - |x|\bigr| \le |h|$,~\eqref{eq:app_uniform_H},~\eqref{eq:app_folded_density}, and~\eqref{eq:app_frozen_chebyshev}, we obtain for every $t > 0$:
\begin{equation}\label{eq:app_frozen_tail_bound}
\sup_{b \in \mathbb{R}^d,\, w^{\mathrm{obs}} \in \mathcal{W}_n,\, u \ge 0} \bigl| \widetilde{H}_{n,b,w^{\mathrm{obs}}}(u) - H_{\rho_n,b}(u) \bigr| \le \frac{2 \psi_n}{\rho_n} + L_\sigma t + \frac{\kappa^2}{(n - 1)(\rho_n - \psi_n) t^2}.
\end{equation}
Choosing $t \asymp (n \rho_n)^{-1/3}$ yields a uniform reference-tail error of order $O\{\psi_n/\rho_n + (n\rho_n)^{-1/3}\}$ whenever $\psi_n/\rho_n \to 0$ and $n \rho_n \to \infty$.

\begin{proof}[Proof of Proposition~\ref{prop:local_power}]
For fixed $\rho \in (0,1)$,~\eqref{eq:app_frozen_tail_bound} vanishes uniformly as $n \to \infty$. Because $T_n^{\mathrm{obs}}(W) = T_{n,0}(W) + \kappa$, Assumption~\ref{ass:joint_gaussian} and continuous mapping imply $\bigl(p_n^A(W), B_n(W)\bigr) \Rightarrow \bigl(H_{\rho,B}(|\kappa + \theta^\top B + \sigma \zeta|), B\bigr)$. Since $|\kappa + \theta^\top b + \sigma \zeta|$ is continuously distributed for every $b$, the rejection boundary has $\mathbb{P}_G$-probability zero, yielding $\Pi_{\rho,j}(\kappa)$ on $C_j$ and $\Pi_\rho(\kappa)$ overall (and analogously $\Pi_{U,j}(\kappa)$, $\Pi_U(\kappa)$, and $\Pi_{J,j}(\kappa)$).

To prove~\eqref{eq:power_perturbation}, fix $b \in \mathbb{R}^d$ and write $m = \theta^\top b$. The symmetric difference $F_b$ between $\{|T| \ge q_{\rho,\alpha}(b)\}$ and $\{|T| \ge q_{0,\alpha}(b)\}$ has conditional null probability $\mathbb{P}_{G,0}(F_b \mid B = b) = |D_b\{q_{\rho,\alpha}(b)\} - \alpha| \le \omega_\rho(b)$. Under shift $\kappa$, the conditional likelihood ratio $L_\kappa(t, b) = \exp\{\kappa(t - m)/\sigma^2 - \kappa^2/(2\sigma^2)\}$ satisfies $\mathbb{E}_{G,0}(L_\kappa^2 \mid B = b) = e^{\kappa^2 / \sigma^2}$. By Cauchy--Schwarz,
\[
\bigl| D_{b,\kappa}\{q_{\rho,\alpha}(b)\} - D_{b,\kappa}\{q_{0,\alpha}(b)\} \bigr| \le \mathbb{E}_{G,0}(L_\kappa \mathbf{1}_{F_b} \mid B = b) \le e^{\kappa^2 / (2\sigma^2)} \sqrt{\omega_\rho(b)}.
\]
Averaging over $B$ (within $C_j$ or unconditionally) and applying Jensen's inequality gives~\eqref{eq:power_perturbation}.
\end{proof}

\begin{proof}[Proof of Theorem~\ref{thm:power_gain} and Theorem~\ref{thm:shrinking_rho}]
For $0 < \alpha < 1/2$, fix $b \in \mathbb{R}^d$, $m = \theta^\top b$, and $q = q_{0,\alpha}(b)$. Because $\mathbb{P}(|\mathcal{N}(m, \sigma^2)| \ge |m|) \ge 1/2 > \alpha$, we have $q > |m|$, so $a_b = (q - m)/\sigma > 0$ and $c_b = (q + m)/\sigma > 0$ satisfy $\bar{\Phi}(a_b) + \bar{\Phi}(c_b) = \alpha$. Differentiating $D_{b,\kappa}(q)$ twice with respect to $\kappa$ at $\kappa = 0$ gives
\[
\left.\frac{\partial^2}{\partial \kappa^2} D_{b,\kappa}(q)\right|_{\kappa=0} = \frac{a_b \phi(a_b) + c_b \phi(c_b)}{\sigma^2}.
\]
Define $\psi(u) = z_{1-u}\phi(z_{1-u})$ on $(0, 1/2)$ with $\psi(0) = 0$. Direct differentiation yields $\psi'(u) = z_{1-u}^2 - 1$ and $\psi''(u) = -2 z_{1-u}/\phi(z_{1-u}) < 0$, so $\psi$ is strictly concave on $(0, 1/2)$. For $u = \bar{\Phi}(a_b)$ and $v = \bar{\Phi}(c_b)$ satisfying $u + v = \alpha$, concavity implies $\psi(u) + \psi(v) \ge (u/\alpha + v/\alpha)\psi(\alpha) = a\phi(a)$ where $a = z_{1-\alpha}$. Differentiating under the expectation (justified by bounded normal-density derivatives for $\sigma > 0$) gives $\Pi_0''(0) \ge a\phi(a)/\sigma^2$, whereas $\Pi_U''(0) = 2c\phi(c)/v^2$ with $c = z_{1-\alpha/2}$. Since $\Pi_0(0) = \Pi_U(0) = \alpha$ and $\Pi_0'(0) = \Pi_U'(0) = 0$ by symmetry, $v^2/\sigma^2 > 2c\phi(c)/\{a\phi(a)\}$---which rearranges to~\eqref{eq:r2_threshold}---ensures $\Pi_0''(0) > \Pi_U''(0)$ and hence $\Pi_0(\kappa) > \Pi_U(\kappa)$ for all sufficiently small $|\kappa| > 0$. (Note that this local gain is not a global dominance across all fixed $\kappa$ and $\sigma \downarrow 0$: if $\sigma \downarrow 0$ at fixed $\kappa > 0$ and $m \sim \mathcal{N}(0, \|\theta\|^2)$ with $\|\theta\| > 0$, $q_{0,\alpha}(B) \to |m|$ yields $\Pi_0(\kappa) \to \Phi(\kappa / (2\|\theta\|))$, which can fall below $\Pi_U(\kappa)$ when $\kappa / \|\theta\| > 2c$.)

For Theorem~\ref{thm:shrinking_rho}, when $\rho_n \downarrow 0$, $\psi_n/\rho_n \to 0$, and $n\rho_n \to \infty$, compactness of $\{b : \|b\| \le R\}$ and positivity of the Gaussian density imply $\sup_{\|b\| \le R} r_{\rho_n}(b) \to 0$ and hence $\sup_{\|b\| \le R} \sup_{t \ge 0} |H_{\rho_n,b}(t) - D_b(t)| \to 0$ for every $R < \infty$. Combining this with~\eqref{eq:app_frozen_tail_bound} and tightness of $B_n(W)$ gives $p_n^A(W) - D_{B_n(W)}(|T_{n,0}(W) + \kappa|) \xrightarrow{\mathbb{P}_n} 0$, so $\bigl(p_n^A(W), B_n(W)\bigr) \Rightarrow \bigl(D_B(|\kappa + \theta^\top B + \sigma \zeta|), B\bigr)$. At $\kappa = 0$, $D_b(|\theta^\top b + \sigma \zeta|) \sim \mathrm{Unif}(0,1)$ for every $b$, independent of $B$, giving limiting size $\alpha$ on every stratum $C_j$ and overall; for $\kappa \neq 0$, absence of boundary atoms yields $\Pi_{0,j}(\kappa)$ and $\Pi_0(\kappa)$.
\end{proof}

\section{Proofs for High-Dimensional CV-Lasso and Oracle Transfer}
\label{app:highdim_proofs}

\subsection{Oracle Coupling and Sampling-Without-Replacement Concentration}

\begin{proof}[Proof of Theorem~\ref{thm:oracle_transfer}]
On $\mathcal{E}_n^{\mathrm{sel}} = \{\widehat{S}_n = S^\circ\}$, $p_n^L(W) = p_n^\circ(W)$, so $|\mathbf{1}\{p_n^L(W) \le \alpha\} - \mathbf{1}\{p_n^\circ(W) \le \alpha\}| \le \mathbf{1}\{(\mathcal{E}_n^{\mathrm{sel}})^c\}$ for all $\alpha \in [0,1]$. Taking conditional expectations given $W \in A_n$ yields
\[
\bigl| \mathbb{P}_{n,\tau}(p_n^L(W) \le \alpha \mid W \in A_n) - \mathbb{P}_{n,\tau}(p_n^\circ(W) \le \alpha \mid W \in A_n) \bigr| \le \mathbb{P}_{n,\tau}\bigl((\mathcal{E}_n^{\mathrm{sel}})^c \,\big|\, W \in A_n\bigr) \le \frac{\eta_{n,\tau}}{\mathbb{P}_n(A_n)},
\]
since $\mathbb{P}_{n,\tau}(W \in A_n) = \mathbb{P}_n(A_n)$. Taking the supremum over $\alpha \in [0,1]$ proves~\eqref{eq:oracle_transfer}.
\end{proof}

\begin{lemma}[Sampling concentration under complete randomization]
\label{lem:sampling_conc}
Suppose $\epsilon \le e_n \le 1 - \epsilon$ for some $\epsilon \in (0, 1/2)$, and let deterministic scalars $f_1, \dots, f_n$ satisfy $\langle f^2 \rangle_n \le V$ with $V \ge 1$ independent of $n$. There exist constants $C, c, u_0 > 0$ depending only on $(\epsilon, V)$ such that for $w \in \{0,1\}$ and $0 < u \le u_0$,
\begin{equation}\label{eq:app_conc}
\mathbb{P}_n\left( \left| \frac{1}{n_w}\sum_{i : W_i = w} f_i - \langle f \rangle_n \right| > u \right) \le C e^{-c n u^2}.
\end{equation}
\end{lemma}

\begin{proof}
Let $\xi_1, \dots, \xi_n$ be independent $\mathrm{Bernoulli}(e_n)$ random variables under law $\mathbb{P}_0$, and put $N = \sum_{i=1}^n \xi_i$. Conditional on $N = n_1$, the joint distribution of $(\xi_1, \dots, \xi_n)$ equals complete randomization $\mathbb{P}_n$. Define $S_f = \sum_{i=1}^n (\xi_i - e_n) f_i$ and $M_f(t) = \mathbb{E}_0(e^{t S_f})$. Because $\xi_i - e_n$ has mean zero and range length $|f_i|$, Hoeffding's lemma implies $M_f(t) \le \exp\bigl(\frac{t^2}{8}\sum_{i=1}^n f_i^2\bigr) \le \exp(n V t^2 / 8)$ for all $t \in \mathbb{R}$.

Define the exponentially tilted probability measure $d\mathbb{P}_t / d\mathbb{P}_0 = e^{t S_f} / M_f(t)$, under which $\xi_1, \dots, \xi_n$ remain independent Bernoulli variables with success probabilities $p_i(t) = e_n e^{t f_i} / (1 - e_n + e_n e^{t f_i})$, and
\begin{equation}\label{eq:app_tilt_id}
\mathbb{E}_0(e^{t S_f} \mid N = n_1) = M_f(t) \frac{\mathbb{P}_t(N = n_1)}{\mathbb{P}_0(N = n_1)}.
\end{equation}
By Markov's inequality on $\langle f^2 \rangle_n \le V$, at least $n/2$ indices satisfy $|f_i| \le \sqrt{2V}$. For $|t| \le 1$, those indices have $p_i(t) \in [\epsilon_*, 1 - \epsilon_*]$ for some $\epsilon_* > 0$ depending only on $(\epsilon, V)$. Thus for $u \in [-\pi, \pi]$,
\[
|\mathbb{E}_t(e^{i u N})| = \prod_{i=1}^n \bigl\{ 1 - 4 p_i(t)(1 - p_i(t)) \sin^2(u/2) \bigr\}^{1/2} \le \exp\{-c_* n \sin^2(u/2)\} \le \exp(-c_{**} n u^2).
\]
Fourier inversion yields $\sup_k \mathbb{P}_t(N = k) \le (2\pi)^{-1} \int_{-\pi}^\pi e^{-c_{**} n u^2}\,du \le C_* n^{-1/2}$, whereas Stirling's formula gives $\mathbb{P}_0(N = n_1) \ge c_*' n^{-1/2}$ uniformly for $e_n \in [\epsilon, 1 - \epsilon]$. Substituting both bounds into~\eqref{eq:app_tilt_id} gives $\mathbb{E}_0(e^{t S_f} \mid N = n_1) \le C_0 e^{n V t^2 / 8}$ for $|t| \le 1$. Applying Chernoff's inequality at $t = 4a/V$ for $0 < a \le V/4$ (and symmetrically to $-S_f$) yields $\mathbb{P}_0(|S_f| > n a \mid N = n_1) \le 2 C_0 \exp(-2 n a^2 / V)$. Since $n_1^{-1}\sum_{W_i=1} f_i - \langle f \rangle_n = S_f / (n e_n)$ and $n_0^{-1}\sum_{W_i=0} f_i - \langle f \rangle_n = -S_f / \{n(1 - e_n)\}$ on $\{N = n_1\}$, setting $a = e_n u$ or $(1 - e_n)u$ proves~\eqref{eq:app_conc}.
\end{proof}

\subsection{Uniform Primal--Dual KKT Construction and CV Invariance}

For arm $w \in \{0,1\}$, define the arm-specific sample Gram matrix and residual score vector:
\[
\widehat{G}_w = \frac{1}{n_w}\sum_{i : W_i = w} \tilde{Z}_i \tilde{Z}_i^\top, \qquad
\widehat{q}_w = \frac{1}{n_w}\sum_{i : W_i = w} \tilde{Z}_i r_i^\circ,
\]
and write the true augmented parameter vector in arm $w$ under~\eqref{eq:sparse_fp} as $\vartheta_w^\circ = (a^\circ + w\tau_n, (\beta^\circ)^\top)^\top$.

\begin{lemma}[Deterministic uniform primal--dual KKT lemma]
\label{lem:deterministic_kkt}
Under Assumption~\ref{ass:lasso_fp}, suppose a realized assignment satisfies, for arm $w \in \{0,1\}$,
\begin{equation}\label{eq:app_good_arm}
\max_{0 \le j \le K_n,\, k \in \tilde{S}^\circ} |\widehat{G}_{w,jk} - G_{jk}| \le \delta_G, \qquad
\|\widehat{q}_w\|_\infty \le c_q \underline{\lambda}_n,
\end{equation}
with $0 < \underline{\lambda}_n \le \overline{\lambda}_n \le \lambda_*$. Then for every $\lambda \in [\underline{\lambda}_n, \overline{\lambda}_n]$, the armwise Lasso objective~\eqref{eq:arm_lasso} has a unique minimizer $(\widehat{a}_w(\lambda), \widehat{\beta}_w(\lambda))$ satisfying $\mathrm{supp}\{\widehat{\beta}_w(\lambda)\} = S^\circ$, $\mathrm{sign}\{\widehat{\beta}_{w,S^\circ}(\lambda)\} = \mathrm{sign}(\beta_{S^\circ}^\circ)$, $\|\widehat{\beta}_w(\lambda) - \beta^\circ\|_\infty \le 2H(1+c_q)\lambda$, and $\|\widehat{\beta}_w(\lambda) - \beta^\circ\|_1 \le 2dH(1+c_q)\lambda$.
\end{lemma}

\begin{proof}
Drop the subscript $w$ for brevity. Because $\|\widehat{G}_{\tilde{S}^\circ\tilde{S}^\circ} - G_{\tilde{S}^\circ\tilde{S}^\circ}\|_\infty \le m \delta_G$ and $H m \delta_G \le 1/2$, the Neumann series implies that $\widehat{G}_{\tilde{S}^\circ\tilde{S}^\circ}$ is invertible (and hence positive definite) with $\|\widehat{G}_{\tilde{S}^\circ\tilde{S}^\circ}^{-1}\|_\infty \le 2H$. Setting $\widehat{\Gamma}_j = \widehat{G}_{j,\tilde{S}^\circ} \widehat{G}_{\tilde{S}^\circ\tilde{S}^\circ}^{-1}$, the identity $\widehat{\Gamma}_j - \Gamma_j = \{(\widehat{G}_{j,\tilde{S}^\circ} - G_{j,\tilde{S}^\circ}) - \Gamma_j(\widehat{G}_{\tilde{S}^\circ\tilde{S}^\circ} - G_{\tilde{S}^\circ\tilde{S}^\circ})\} \widehat{G}_{\tilde{S}^\circ\tilde{S}^\circ}^{-1}$ gives $\|\widehat{\Gamma}_j - \Gamma_j\|_1 \le 2 m H(1 + L)\delta_G \le \gamma/4$ for all $j \notin \tilde{S}^\circ$. Thus $\|\widehat{\Gamma}_j\|_1 \le L + \gamma/4$ and $|\widehat{\Gamma}_j v_{\tilde{S}^\circ}| \le 1 - 3\gamma/4$.

For any $\lambda \in [\underline{\lambda}_n, \overline{\lambda}_n]$, construct the active-restricted candidate $\widetilde{\vartheta}$ by $\widetilde{\vartheta}_{\tilde{S}^\circ} = \vartheta_{\tilde{S}^\circ}^\circ + \widehat{G}_{\tilde{S}^\circ\tilde{S}^\circ}^{-1}(\widehat{q}_{\tilde{S}^\circ} - \lambda v_{\tilde{S}^\circ})$ and $\widetilde{\vartheta}_{(\tilde{S}^\circ)^c} = 0$. Then
\[
\|\widetilde{\vartheta}_{\tilde{S}^\circ} - \vartheta_{\tilde{S}^\circ}^\circ\|_\infty \le 2H(c_q \underline{\lambda}_n + \lambda) \le 2H(1 + c_q)\lambda \le 2H(1 + c_q)\lambda_* = \frac{b_0}{2},
\]
so every active slope coordinate in $S^\circ$ retains its true sign $\mathrm{sign}(\beta_k^\circ)$, and the active KKT equations (including zero score on the unpenalized intercept coordinate $0$, where $v_0 = 0$) hold by construction. For any inactive coordinate $j \notin \tilde{S}^\circ$, the empirical residual score at $\widetilde{\vartheta}$ equals $\widehat{q}_j - \widehat{\Gamma}_j \widehat{q}_{\tilde{S}^\circ} + \lambda \widehat{\Gamma}_j v_{\tilde{S}^\circ}$, whose magnitude is bounded by
\[
(1 + \|\widehat{\Gamma}_j\|_1) c_q \underline{\lambda}_n + \lambda |\widehat{\Gamma}_j v_{\tilde{S}^\circ}| \le (L + 2) c_q \lambda + \left(1 - \frac{3\gamma}{4}\right)\lambda = \left(1 - \frac{\gamma}{2}\right)\lambda < \lambda.
\]
Strictness of all inactive KKT inequalities ensures that every global minimizer of~\eqref{eq:arm_lasso} vanishes outside $\tilde{S}^\circ$, and positive definiteness of $\widehat{G}_{\tilde{S}^\circ\tilde{S}^\circ}$ guarantees uniqueness on $\tilde{S}^\circ$. Because~\eqref{eq:app_good_arm} does not depend on $\lambda$, these conclusions hold simultaneously across $[\underline{\lambda}_n, \overline{\lambda}_n]$.
\end{proof}

\begin{proof}[Proof of Theorem~\ref{thm:uniform_lasso}, Proposition~\ref{prop:cv_invariance}, and Corollary~\ref{cor:combined_guarantees}]
Define the joint event $\mathcal{G}_n = \bigcap_{w=0}^1 \bigl\{ \max_{0 \le j \le K_n, k \in \tilde{S}^\circ} |\widehat{G}_{w,jk} - G_{jk}| \le \delta_G,\; \|\widehat{q}_w - \mu_n\|_\infty \le (c_q/2)\underline{\lambda}_n \bigr\}$. Under Assumption~\ref{ass:penalty_interval}, $\|\mu_n\|_\infty \le (c_q/2)\underline{\lambda}_n$ implies $\|\widehat{q}_w\|_\infty \le c_q \underline{\lambda}_n$ on $\mathcal{G}_n$, so Lemma~\ref{lem:deterministic_kkt} yields $\widehat{S}_{n,0} = \widehat{S}_{n,1} = S^\circ$ (and hence $\widehat{S}_n = S^\circ$) for every $\lambda \in [\underline{\lambda}_n, \overline{\lambda}_n]$, which immediately covers any data-driven $\widehat{\lambda}_w \in [\underline{\lambda}_n, \overline{\lambda}_n]$ chosen by cross-validation. By Cauchy--Schwarz and Assumption~\ref{ass:lasso_fp}(ii), $\langle (\tilde{Z}_{ij} r_i^\circ)^2 \rangle_n \le \{\langle \tilde{Z}_{ij}^4 \rangle_n \langle (r_i^\circ)^4 \rangle_n\}^{1/2} \le M$ and $\langle (\tilde{Z}_{ij}\tilde{Z}_{ik})^2 \rangle_n \le M$. Applying Lemma~\ref{lem:sampling_conc} to each of the $2(K_n + 1)$ score entries at threshold $(c_q/2)\underline{\lambda}_n \le (c_q/2)\lambda_*$ and each of the $2m(K_n + 1)$ active-column Gram entries at fixed threshold $\delta_G$ (with $m = d + 1$ fixed) via a union bound yields $\mathbb{P}_{n,0}(\mathcal{G}_n^c) \le \eta_n^\star$ in~\eqref{eq:eta_bound}.

For Proposition~\ref{prop:cv_invariance}, fix $W$, the CV folds, the grid, and tie-breaking. Adding $\tau$ to all treated responses shifts $(a, \beta) \mapsto (a + \tau, \beta)$ bijectively between minimizer sets on every training fold and on the full treated arm because all residuals $y_i^{\mathrm{obs}} - a - Z_i^\top \beta$ and the slope penalty $\lambda\|\beta\|_1$ are unchanged. Validation predictions shift by $+\tau$ alongside validation outcomes, leaving every fold's squared validation loss---and hence $\widehat{\lambda}_1$, $\widehat{\beta}_1(\widehat{\lambda}_1)$, and $\widehat{S}_n$---completely invariant to $\tau$.

Finally, Corollary~\ref{cor:combined_guarantees}(i) follows by combining Proposition~\ref{prop:quantitative_decomp} for $p_n^\circ$ with Theorem~\ref{thm:oracle_transfer} and Theorem~\ref{thm:uniform_lasso} via the triangle inequality; part~(ii) follows similarly from Proposition~\ref{prop:local_power}, Theorem~\ref{thm:oracle_transfer}, Proposition~\ref{prop:cv_invariance}, and Theorem~\ref{thm:shrinking_rho}.
\end{proof}

\section{Numerical Evaluation of Asymptotic Size Distortion}
\label{app:numerical_size}

Theorem~\ref{thm:gaussian_size} and Proposition~\ref{prop:distortion_bounds} enable practitioners to evaluate the pointwise conditional size $g_{\rho,\alpha}(b) = D_b\{H_{\rho,b}^{-1}(\alpha)\}$ (or cell-averaged size $S_{\rho,j}(\alpha)$) numerically prior to running the CFRT, providing a practical diagnostic for choosing the target acceptance probability $\rho$.

\paragraph{Monte Carlo evaluation and sample plug-in diagnostic.}
Given dimension $d$, standardized realized imbalance $b = B_n(w^{\mathrm{obs}})$, explanatory power $R^2$ (or parameter pair $(\theta, \sigma)$), and candidate acceptance probability $\rho \in (0,1]$:
\begin{enumerate}[label=(\arabic*)]
    \item Compute the squared radius $r_\rho(b)^2 = F_{\chi_d^2(\|b\|^2)}^{-1}(\rho)$ (with $r_1(b) = +\infty$ corresponding to UFRT).
    \item Draw a large Gaussian sample $B' \sim \mathcal{N}_d(0, I_d)$ restricted to $\|B' - b\| \le r_\rho(b)$ together with independent $\zeta' \sim \mathcal{N}(0,1)$ to form empirical quantiles of $|T_0'| = |\theta^\top B' + \sigma \zeta'|$, estimating $\widehat{q}_{\rho,\alpha}(b) = \widehat{H}_{\rho,b}^{-1}(\alpha)$.
    \item Evaluate the exact conditional Gaussian tail $D_b\{\widehat{q}_{\rho,\alpha}(b)\} = \bar{\Phi}\bigl(\{\widehat{q}_{\rho,\alpha}(b) - \theta^\top b\}/\sigma\bigr) + \Phi\bigl(\{-\widehat{q}_{\rho,\alpha}(b) - \theta^\top b\}/\sigma\bigr)$, yielding the plug-in conditional size $\widehat{g}_{\rho,\alpha}(b)$ and distortion $\widehat{g}_{\rho,\alpha}(b) - \alpha$.
\end{enumerate}
In empirical applications where $(\theta, \sigma)$ are unknown, we replace them with consistent finite-population regression estimators $(\widehat{\theta}_n, \widehat{\sigma}_n)$ computed on the selected covariates $Z_{\cdot, \widehat{S}_n}$ (as reported in Table~\ref{tab:size_est_realdata}).

\paragraph{One-dimensional numerical illustration.}
Consider a balanced single-covariate design ($d = 1, e = 0.5$) normalized so that $\{e(1-e)\}^{-1} s_{Y(0)}^2 = \{e(1-e)\}^{-1} s_Z^2 = 1$, under which $b = \sqrt{n}\Delta$, $\theta = \sqrt{R^2}$, and $\sigma = \sqrt{1 - R^2}$. Table~\ref{tab:cfrt_size} reports the asymptotic one-sided and two-sided conditional rejection rates at nominal level $\alpha = 0.05$ across $R^2 \in \{0.8, 0.3\}$, standardized imbalance $b \in \{0, 1, 2, 3\}$, and $\rho \in \{0.001, 0.05, 1\}$ (where $\rho = 1$ denotes unconditional randomization).

\begin{table}[htbp]
\centering
\caption{Asymptotic conditional size at nominal level $\alpha = 0.05$ across $(R^2, b = \sqrt{n}\Delta, \rho)$ in a one-dimensional design.}
\label{tab:cfrt_size}
\small\setlength{\tabcolsep}{10pt}
\begin{tabular}{@{}ccccc@{}}
\toprule
$R^2$ & $b = \sqrt{n}\Delta$ & $\rho$ & Conditional size (one-sided) & Conditional size (two-sided) \\
\midrule
0.8 & 0 & 0.001 & 0.0517 & 0.0513 \\
0.8 & 0 & 0.050 & 0.0484 & 0.0490 \\
0.8 & 0 & 1 (UFRT) & 0.0001 & 0.0000 \\
0.8 & 1 & 0.001 & 0.0499 & 0.0499 \\
0.8 & 1 & 0.050 & 0.0484 & 0.0484 \\
0.8 & 1 & 1 (UFRT) & 0.0454 & 0.0085 \\
0.8 & 2 & 0.001 & 0.0495 & 0.0495 \\
0.8 & 2 & 0.050 & 0.0538 & 0.0538 \\
0.8 & 2 & 1 (UFRT) & 0.6213 & 0.3492 \\
0.8 & 3 & 0.001 & 0.0529 & 0.0529 \\
0.8 & 3 & 0.050 & 0.3912 & 0.3912 \\
0.8 & 3 & 1 (UFRT) & 0.9895 & 0.9466 \\
\midrule
0.3 & 0 & 0.001 & 0.0518 & 0.0512 \\
0.3 & 0 & 0.050 & 0.0491 & 0.0493 \\
0.3 & 0 & 1 (UFRT) & 0.0250 & 0.0190 \\
0.3 & 1 & 0.001 & 0.0498 & 0.0499 \\
0.3 & 1 & 0.050 & 0.0492 & 0.0492 \\
0.3 & 1 & 1 (UFRT) & 0.0959 & 0.0468 \\
0.3 & 2 & 0.001 & 0.0495 & 0.0495 \\
0.3 & 2 & 0.050 & 0.0555 & 0.0554 \\
0.3 & 2 & 1 (UFRT) & 0.2577 & 0.1502 \\
0.3 & 3 & 0.001 & 0.0525 & 0.0525 \\
0.3 & 3 & 0.050 & 0.1360 & 0.1359 \\
0.3 & 3 & 1 (UFRT) & 0.5017 & 0.3515 \\
\bottomrule
\end{tabular}
\end{table}

\begin{figure}[htbp]
    \centering
    \includegraphics[width=0.95\linewidth]{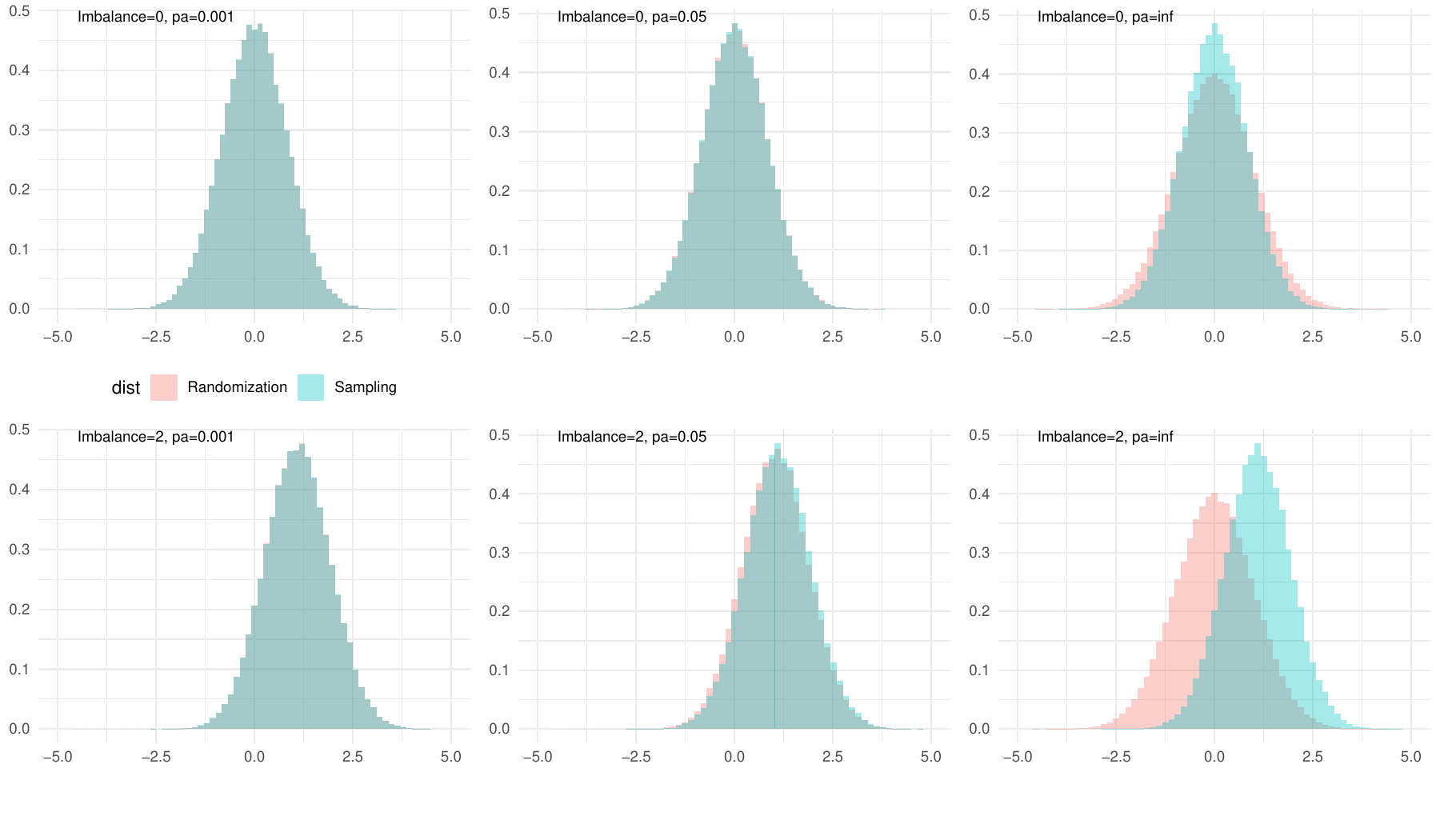}
    \caption{Asymptotic neighborhood reference distribution versus exact conditional sampling distribution ($R^2=0.3$).}
    \label{fig:grid_R2_03}
\end{figure}
\begin{figure}[htbp]
    \centering
    \includegraphics[width=0.95\linewidth]{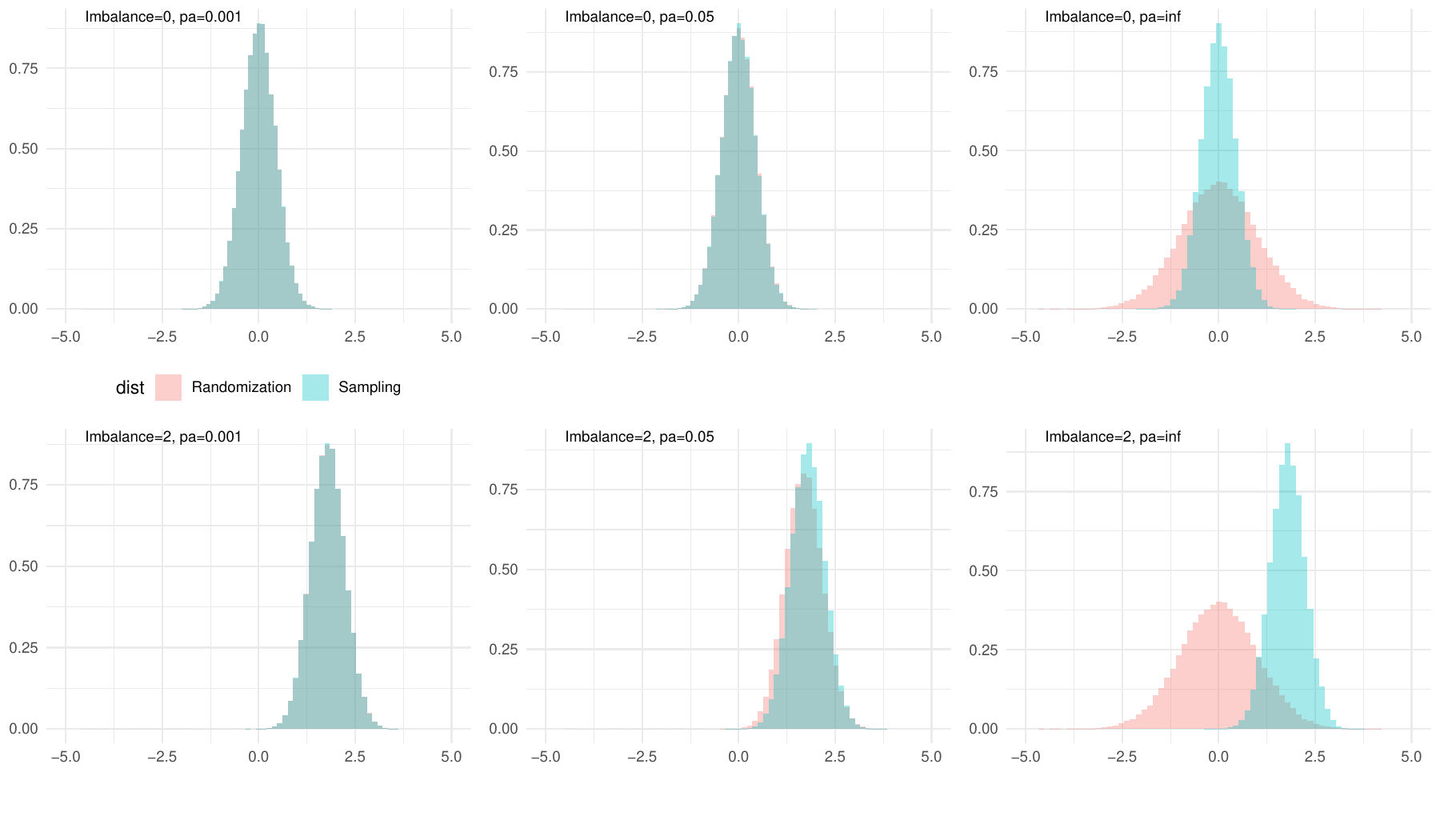}
    \caption{Asymptotic neighborhood reference distribution versus exact conditional sampling distribution ($R^2=0.8$).}
    \label{fig:grid_R2_08}
\end{figure}

As Table~\ref{tab:cfrt_size} illustrates, unconditional randomization ($\rho = 1$) severely under-rejects when $b = 0$ (0.0000 at $R^2 = 0.8$) and severely over-rejects when $b \ge 2$ (up to 0.9466 at $b = 3, R^2 = 0.8$). A relaxed neighborhood ($\rho = 0.05$) performs well for moderate imbalances ($b \le 2$), but exhibits noticeable mean-pull distortion at extreme realizations ($b = 3$) when $R^2$ is high. Setting $\rho = 0.001$ tightly localizes $U_b$ around zero and maintains conditional size between 0.0495 and 0.0529 across every examined scenario.

\end{document}